%% file: main_AGF.tex
\documentclass[
    aps,prb,twocolumn,
	groupedaddress,superscriptaddress,
	amsfonts,amssymb,amsmath,
	citeautoscript,longbibliography,
	letterpaper, nofootinbib
	]{revtex4-2}

\input{main-setup}

\graphicspath{{figures/}}
\setboolean{togglecomments}{false}
\setboolean{toggletodos}{true}
\setboolean{togglechanges}{false} 
\usepackage[dvipsnames]{xcolor}

\begin{document}
\title{Entanglement-based inverse design of chiral topological phases}

\author{Gad-David Weiss$^\bigstar$}
\email{weissg90@mit.edu}
\affiliation{
    Department of Physics,
    Massachusetts Institute of Technology,
    Cambridge, Massachusetts 02139, USA
}
\affiliation{
    Department of Physics,
    ETH Zurich,
    8093 Zurich, Switzerland
}

\author{Andr\'e Grossi \surname{Fonseca}$^\bigstar$}
\email{agfons@mit.edu}
\affiliation{
    Department of Physics,
    Massachusetts Institute of Technology,
    Cambridge, Massachusetts 02139, USA
}
\affiliation{
    The NSF AI Institute for Artificial Intelligence and Fundamental Interactions
}

\author{Taige \surname{Wang}}
\affiliation{Materials Research Laboratory, Massachusetts Institute of Technology, Cambridge, MA 02139, USA}
\affiliation{
    Department of Physics, Harvard University, Cambridge, MA 02138, USA
}

\author{Marin Solja\v{c}i\'c}
\affiliation{
    Department of Physics,
    Massachusetts Institute of Technology,
    Cambridge, Massachusetts 02139, USA
}
\affiliation{
    The NSF AI Institute for Artificial Intelligence and Fundamental Interactions
}
\affiliation{
    Research Laboratory of Electronics,
    Massachusetts Institute of Technology,
    Cambridge, Massachusetts 02139, USA\\
    $^\bigstar$ denotes equal contribution}

\begin{abstract}
Identifying microscopic Hamiltonians that realize a desired quantum phase is an inverse problem that becomes costly as the number of tunable parameters grows. We introduce a strategy for inverse designing chiral topological phases by targeting features of their low-lying entanglement spectrum via gradient-free optimization. We illustrate this approach for integer and fractional Chern insulators in an extended Haldane model, employing infinite density-matrix renormalization group calculations. Our work broadens quantum inverse design by turning ground-state entanglement into an objective for phase search. 
\end{abstract}
\maketitle 

\section{Introduction}

Generic many-body systems are plagued by the infamous ``many-body problem'', in which the size of the Hilbert space grows exponentially with system size, rendering exact calculations beyond reach except on small systems. Even when the \emph{forward} problem of determining the ground state of a specified Hamiltonian is tractable, a distinct \emph{inverse} problem remains~\cite{chertkov2018computational,pakrouski2020automatic,inui2023inverse,greiter2018method, fonseca2026gradientbasedsearchquantumphases}: given a quantum phase of interest, which microscopic Hamiltonians realize it as their ground state? Answering this question is crucial, as it allows one to study in detail the phase's stability, competing orders, and the precise conditions in which it is favored, opening the way for experimental realizations. However, an exhaustive search over the parameter space of a Hamiltonian suffers from yet another exponential cost, due to the ``curse of dimensionality'': searching for a phase on a grid with $m$ values along each of $d$ tunable parameters requires $m^d$ many-body calculations [\cref{fig:es-loss-schematic}a].
This makes brute-force grid searches intractable for sufficiently high-dimensional parameter spaces, even when a single calculation is affordable.

To tackle this inverse problem, some of us recently introduced ``target-phase optimization''~\cite{fonseca2026gradientbasedsearchquantumphases}. The idea of the method is to first encode characteristic properties of the desired phase in a scalar function $\mathcal{L}$, dubbed ``target-phase loss function'', in such a way that the minima of this function in parameter space correspond to regions where the target phase is the most stable. Then, searching for the phase becomes equivalent to optimizing $\mathcal{L}$, as shown in \cref{fig:es-loss-schematic}a, for which there is a slew of numerical methods available. At each iteration of the optimization in Hamiltonian parameter space, a many-body solver of choice is used to compute the quantities needed to evaluate the loss. An optimizer then uses those evaluations to propose moves, so as to minimize the loss function. 

In our earlier work, we showed examples of target-phase loss functions for several phases, including topologically ordered states, density waves and Fermi liquids~\cite{fonseca2026gradientbasedsearchquantumphases,morasoto2026readrezayi}, as well as superconductors~\cite{fonseca2026zoology}, evaluated through exact diagonalization (ED). However, the exponential cost of ED restricts such searches to small systems, often in truncated Hilbert spaces, which introduces an uncontrolled approximation to calculations. 
This motivates loss functions built from quantities that can be computed through other solvers.

The density-matrix renormalization group (DMRG) provides a reliable way to compute ground states in many systems beyond the size limits of ED~\cite{white1992density,schollwock2011density}. DMRG variationally optimizes a matrix product state (MPS), a compact representation for ground states with bounded bipartite entanglement. Because it is a variational method, DMRG also avoids the sign problem plaguing quantum Monte Carlo, making it a standard tool across a wide variety of one-dimensional and quasi-two-dimensional systems. On a cylinder, infinite DMRG (iDMRG) gives direct access to bulk properties in the infinite-length limit at fixed circumference~\cite{mcculloch2008infinite,cincio2013characterizing,zaletel2013topological,motruk2016density}.
Crucially, the Schmidt coefficients of the iDMRG ground-state MPS also give direct access to the \emph{real-space entanglement spectrum}. Its low-lying structure can encode universal information about the ground state~\cite{li2008entanglement}, and has been used to characterize a wide range of many-body phases, including symmetry-broken orders and Mott insulators~\cite{kolley2013entanglement,PhysRevLett.110.260403}, gapless critical phases~\cite{lauchli2013operator,huang2024emergent}, symmetry-protected topological phases~\cite{pollmann2010entanglement,hughes2011inversion,turner2011topological}, and topological order~\cite{li2008entanglement,schuch2013topological,bauer2014chiral,szasz2020chiral}. 

In this work, we leverage the universality of the low-lying entanglement spectrum to construct target-phase loss functions for inverse designing quantum phases. We focus on chiral topological order, whose entanglement spectrum reflects the chirality and level multiplicities of the edge conformal field theory~\cite{li2008entanglement, chandran2011bulkedge,qi2012general,dubail2012edge}. We use these two features to construct a loss function from the momentum-resolved entanglement spectrum on a cylinder. We illustrate our construction by searching for integer and fractional Chern insulators in a simple lattice model, which we show provides a computationally cheaper alternative to grid search, even in complex, high-dimensional parameter spaces. Our work provides a blueprint for targeting phases via entanglement-based features, thereby expanding the scope of inverse design methods in quantum many-body physics.

\section{Entanglement spectrum and target-phase optimization}
\label{sec:entanglement-loss}

Consider a many-body ground state $\lvert\Psi\rangle$ and a spatial bipartition into regions $A$ and $B$. The density matrix of the full system is $\rho=\lvert\Psi\rangle\langle\Psi\rvert$, and the reduced density matrix of $A$ is $\rho_A=\operatorname{Tr}_B\rho$. We define the entanglement spectrum as the eigenvalues (or entanglement levels) $\xi_n=-\log p_n$ of the entanglement Hamiltonian $H_E=-\log\rho_A$, where $p_n$ are eigenvalues of $\rho_A$, also known as the Schmidt weights. The lowest entanglement levels correspond to the Schmidt states with the largest weights. The spectrum contains rich information beyond the entanglement entropy about the ground state and its entanglement structure, including the multiplicities of the Schmidt levels and distribution among symmetry sectors. These patterns have been used to characterize a wide variety of quantum phases~\cite{kolley2013entanglement,huang2024emergent,pollmann2010entanglement,schuch2013topological}.

In iDMRG, we use a cylinder geometry throughout with $L_y$ unit cells along the periodic direction, and restrict to number-conserving Hamiltonians, which then implies charge conservation and translation symmetry around the cylinder. Therefore, each entanglement level $\xi_n$ can be labeled by a subsystem charge $q$ (say, on the left part of the cut) and transverse momentum $k_y$, giving a symmetry-resolved entanglement spectrum $\xi_n(q,k_y)$~\cite{zaletel2013topological,Grushin2015}. We express both labels relative to those of the lowest entanglement level, which we take to be in $k_y = 0, q = 0$. We focus exclusively on the charge sector of the overall lowest level $q = 0$, and therefore drop the charge label for ease of notation. We take the entanglement spectrum to be sorted in each symmetry sector $\xi_{1}(k_y)\leq\xi_{2}(k_y)\leq\cdots$, and we label $k_y$ values by integer momentum indices in units of $2\pi/ L_y \operatorname{mod} L_y$, \ie $k_y = 0, 1,...,L_y-1$.

\begin{figure}
    \centering  \includegraphics[width=\columnwidth]{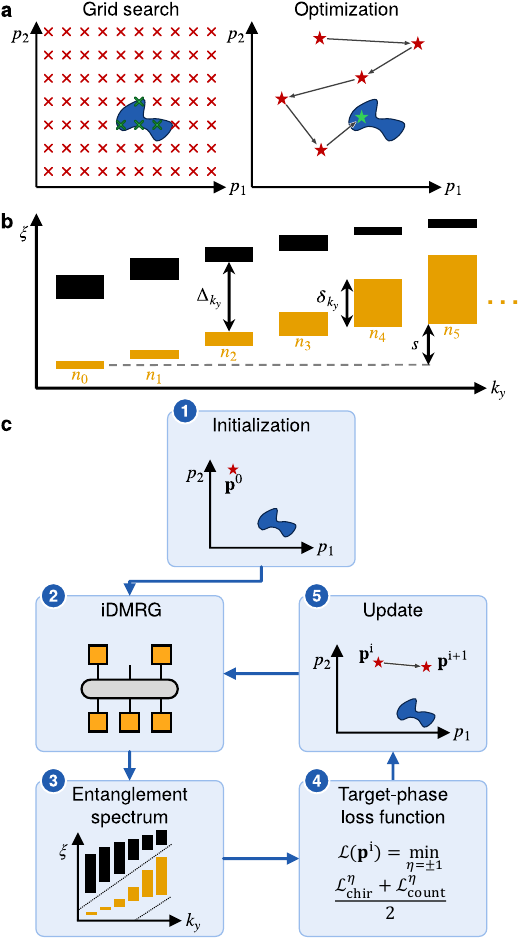}
    \caption{
        Overview of the target-phase optimization framework.
        (a)
        Schematic comparison between a uniform grid search and optimization towards a target phase (blue blob), in the parameter space of a Hamiltonian $H(p_1, p_2)$.
        (b) Schematic depiction of the entanglement spectrum of a chiral topological phase in a cylinder geometry, with entanglement levels $\xi$ shown as a function of transverse momentum $k_y$.
        (c)
        Schematic workflow for target-phase optimization through iDMRG.
    }
    \label{fig:es-loss-schematic}
\end{figure}

For chiral topological phases, Li and Haldane conjectured a bulk-edge correspondence relating the low-lying entanglement spectrum to the level counting of the conformal field theory (CFT) describing the edge states~\cite{li2008entanglement,chandran2011bulkedge}. Intuitively, a spatial cut provides a ``virtual'' boundary along which this edge structure can appear~\cite{fidkowski2010entanglement,qi2012general,dubail2012edge}. The low-lying entanglement branch is then characterized by two essential features: it is chiral, and has characteristic multiplicities which can be predicted from the edge CFT. For example, for the Laughlin state, the excitations within a fixed $q$ sector are generated by the modes of a single compact chiral boson~\cite{wen1990chiral}. At momentum $k_y$, the entanglement level multiplicity $n_{k_y}$ is the number of integer partitions of $k_y$, yielding $n_0 = 1, n_1 = 1, n_2 = 2,n_3 = 3,n_4 = 5,n_5 = 7,\ldots$~\cite{Grushin2015}. In a microscopic ground state, these levels typically form a low-lying branch separated from higher levels by an entanglement gap, which eventually closes for large enough $k_y$ [\cref{fig:es-loss-schematic}b].

We now use these two essential features of the low-lying entanglement spectrum, \ie chirality and level count, to construct a target-phase loss function \cite{fonseca2026gradientbasedsearchquantumphases}, which is a scalar function of the Hamiltonian parameters $\mathbf{p}$ that is minimized when both conditions are satisfied. First, we define a chirality loss function $\mathcal{L}_{\operatorname{chir}}$, which when minimized enforces a chiral spectrum, \ie the lowest entanglement level in each momentum sector rises monotonically as a function of $k_y$. 
We define
\begin{equation}
\label{eq:es-chirality-loss}
\mathcal L^{\eta}_{\mathrm{chir}}(\mathbf{p})
=\frac{1}{\mathcal{N}_{\mathrm{chir}}}\sum_{k_y=0}^{L_y-2}
\left(\frac{[\xi_1(\eta k_y)-\xi_1(\eta k_y+\eta)]_+}{s+\varepsilon}\right)^2,
\end{equation}
where $\mathcal{N}_{\mathrm{chir}}= \lfloor (L_y-1)/2 \rfloor$ is a normalization to be explained below, $\eta = \pm 1$ denotes the chirality of the branch, $[x]_+ \equiv \max(0, x)$ is the ramp function, $s \equiv \max_{k_y} \xi_1(k_y) - \min_{k_y} \xi_1(k_y)$ is the total spread of the lowest entanglement levels, and $\varepsilon$ is a small positive constant that avoids division by zero [\cref{fig:es-loss-schematic}b].
In each term of the sum, the numerator exactly vanishes if the entanglement level in the next $k_y$ moves up, and therefore the chirality loss is lower bounded by zero, corresponding to the case of an increasing sequence of lowest entanglement levels of the chosen chirality.
Each pair of $k_y$ sectors which move downward gets penalized in the sum, with larger drops receiving a larger penalty.
Any two consecutive steps have a total downward drop of at most $s$, so the sum of their squared contributions is at most $1$, taking $\varepsilon=0$ for simplicity. Therefore, the unnormalized sum is bounded above by $\lfloor (L_y-1)/2\rfloor$, in the maximally non-chiral case of a zig-zag pattern in which $\xi_1(\eta k_y)-\xi_1(0)$ is zero for even $k_y$ and $s$ for odd $k_y$. Thus, for our choice of $\mathcal{N}_{\mathrm{chir}}$ the chirality loss obeys $0\leq\mathcal L^{\eta}_{\mathrm{chir}}\leq 1$.

Next, we define a count loss function $\mathcal{L}_{\mathrm{count}}$, which when minimized enforces that the low-lying entanglement levels form groups with multiplicities predicted by the edge CFT, which we take to be known beforehand. In each momentum sector, we take the expected number of levels from the bottom of the spectrum and ask how well this multiplet is separated from the levels above it. The multiplet is taken to be perfectly separated when the gap above it is at least as large as its spread.

More precisely, let $n_{k_y}$ be the expected count in momentum sector $k_y$, which we enforce up to sector $k_y^\mathrm{max}$. For chirality $\eta$, we define the multiplet spread $\delta^\eta_{k_y} = \xi_{n_{k_y}}(\eta k_y)-\xi_1(\eta k_y)$ and gap to higher levels
$\Delta^\eta_{k_y} = \xi_{n_{k_y}+1}(\eta k_y)-\xi_{n_{k_y}}(\eta k_y)$ [\cref{fig:es-loss-schematic}b].
The count loss function then becomes
\begin{equation}
\label{eq:es-counting-loss}
\mathcal L^\eta_{\mathrm{count}}(\mathbf{p})
=\frac{1}{\mathcal{N}_\mathrm{count}}\sum_{k_y = 0}^{k_y^\mathrm{max}}
\left(\frac{[\delta^\eta_{k_y}-\Delta^\eta_{k_y}]_+}{\delta^\eta_{k_y}+\Delta^\eta_{k_y}+\varepsilon}\right)^2,
\end{equation}
where $\mathcal{N}_\mathrm{count}$ is the number of momentum sectors for which the associated count is greater than one, and $\varepsilon$ is a positive regularizer as in the chirality loss.
In each term of the sum, the numerator vanishes if the gap $\Delta^\eta_{k_y}$ is at least as large as the width $\delta^\eta_{k_y}$. When the multiplet is wider than the gap, the ramp function penalizes the excess width, which is normalized by the scale $\delta^\eta_{k_y}+\Delta^\eta_{k_y}+\varepsilon$. Since $0\leq[\delta^\eta_{k_y}-\Delta^\eta_{k_y}]_+\leq\delta^\eta_{k_y}+\Delta^\eta_{k_y}$, each squared term is bounded by one. 
Because by definition sectors in which the expected multiplet count is one do not contribute to the sum, there are at most $\mathcal{N}_\mathrm{count}$ non-zero terms in the sum, yielding $0\leq\mathcal L^\eta_{\mathrm{count}}\leq 1$. A vanishing loss means that every tested momentum sector meets the width-to-gap criterion.

Finally, we combine the chirality and count losses by averaging them. Because we do not know a priori what the chirality of the entanglement spectrum will be, we minimize over both chiralities to obtain
\begin{equation}
\label{eq:es-total-loss}
\mathcal L(\mathbf{p})
=\min_{\eta=\pm1}\frac{\mathcal L^{\eta}_{\mathrm{chir}}
+\mathcal L^{\eta}_{\mathrm{count}}}{2}.
\end{equation}
The goal of this definition is that values of $\mathcal L$ near zero, which can be found by minimizing this function through optimization, identify regions of parameter space where the entanglement spectrum is chiral and closely obeys the expected counts, which serve as proxies for the target chiral topological phase.

We now briefly explain our target-phase optimization workflow, schematically shown in \cref{fig:es-loss-schematic}c, and detail it further in the Supplemental Material.
We first initialize the algorithm at some parameter point $\mathbf p^0$.
We then perform an iDMRG calculation, from which we extract the momentum-resolved entanglement spectrum. This in turn is used to evaluate the loss function \cref{eq:es-total-loss}, which then informs the optimizer where to move in parameter space, and so on. 
The most well-known way of minimizing a function is through gradient-based optimization, which for efficiency and stability would require a  differentiable iDMRG calculation, with gradients evaluated via backpropagation. Although this program may be possible to implement~\cite{liao2019differentiable}, its technical difficulty motivates the use of gradient-free optimization techniques.
We use Bayesian optimization~\cite{mockus1975bayesian,jones1998efficient}, which has been shown to be effective at locating target quantum phases in moderately large parameter spaces~\cite{morasoto2026readrezayi}.

To reduce the cost of each loss evaluation, we perform the initial search at a modest bond dimension $\chi$ and restrict iDMRG to a fixed total-momentum sector $K_y$ motivated by the target phase, as discussed below. We choose $\chi$ large enough to be able to represent the target ground state, and later we do a more thorough computation of the ground state, at both larger $\chi$ and across all $K_y$, for all low-loss parameter points, if any.
If the iDMRG calculation fails to converge or if the entanglement spectrum contains too few levels to evaluate the count loss for both chiralities, we assign to this parameter point the maximum loss $\mathcal L(\mathbf p)=1$. The idea is that, by including these penalties when fitting the Gaussian process, the optimizer is steered away from regions where the entanglement spectrum cannot be reliably evaluated at the bond dimension used in the search.

\section{Integer Chern insulators in extended Haldane model}
\label{sec:integer-chern-insulator}

\begin{figure}[t]
    \centering
    \includegraphics[width=\columnwidth]{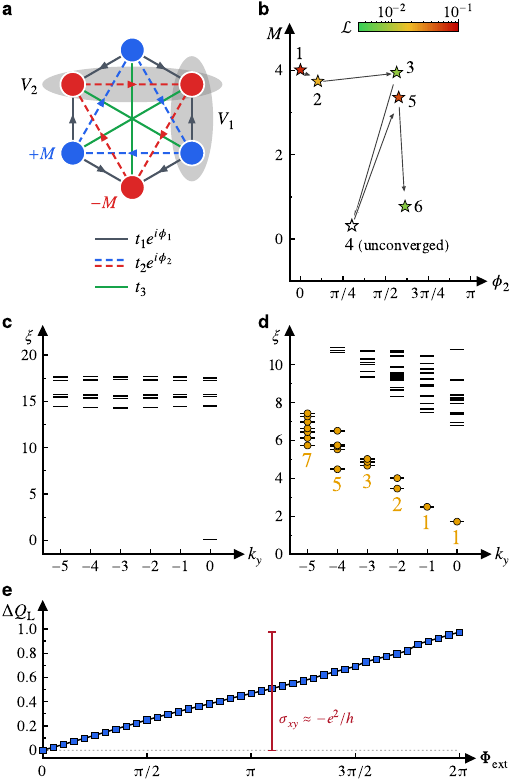}
    \caption{
        Target-phase optimization for integer Chern insulators.
        (a) Extended interacting Haldane model used for phase search.
        (b) 2D projection of optimization trajectory in $(\phi_2, M)$ space, which is initialized at $\mathbf{p}^0 = (\phi_1,t_2,\phi_2,t_3,M,V_1,V_2) = (0, 1, 0, 0, 4, 0.25, 0)$, and terminates at $\mathbf{p}^5 = (1.44, 0.63, 1.93, 1.13, 0.76, 0.18, 0.86)$ after six iterations.
        (c) Entanglement spectrum at initial point $\mathbf{p}^0$.
        (d) Entanglement spectrum at final point $\mathbf{p}^5$. Expected chiral boson counts are indicated in orange.
        (e) Pumped charge $\Delta Q_L$ as a function of adiabatically threaded flux $\Phi_{\mathrm{ext}}$.
    }
    \label{fig:ci}
\end{figure}

We now apply target-phase optimization with iDMRG to search for integer Chern insulators. In the non-interacting limit for a fully filled lowest band, an integer Chern insulator is realized when this band is gapped and has a nonzero Chern number $C$~\cite{thouless1982quantized}. Such bands arise naturally in lattice models with broken time-reversal symmetry. The phase survives the introduction of interactions as long as the bulk gap remains open, so we expect it to occupy relatively large swaths of the parameter space. This makes the phase relatively straightforward to find, and its well-understood edge theory provides a benchmark for our entanglement-spectrum loss. We illustrate the search with a single optimization trajectory and analyze search performance more systematically for fractional Chern insulators in the next section.

The edge of a $|C|=1$ Chern insulator hosts a single chiral fermion channel, which can equivalently be described by a chiral boson mode via bosonization~\cite{hatsugai1993chern,wen1990chiral}. The correspondence between the real-space entanglement spectrum and the edge theory directly relates the edge mode degeneracies to multiplet counts in the low-lying entanglement levels of fixed charge and momentum sectors~\cite{li2008entanglement}. In a fixed charge sector, the edge excitations are generated by bosonic modes with integer momenta $|k_y|=0,1,\ldots,L_y-1$, in units of $2\pi/L_y$ and measured along the direction of propagation. Occupying mode $k_y$ a total of $m_{k_y}$ times adds $k_y m_{k_y}$ units of momentum. Then, the number of states $n_{k_y}$ at momentum $k_y$, and therefore the multiplet count of the entanglement spectrum, is the number of nonnegative integer solutions to $k_y=\sum_{k_y > 0}k_y m_{k_y}$, or equivalently the number of integer partitions of $k_y$. This gives $n_0 = 1, n_1 = 1, n_2 = 2, n_3 = 3, n_4 = 5, n_5 = 7,\ldots$ for an integer Chern insulator, thereby fixing the entanglement counts used in the count loss function. The opposite chirality, \ie a Chern insulator with flipped Chern number sign, gives the same sequence in the opposite momentum direction.

Numerically, a low-lying entanglement spectrum with the expected counts provides evidence for a Chern insulator, but additional information is necessary to establish the nature of the ground state. For this, we use charge pumping: following Laughlin's argument, we thread flux $\Phi_{\mathrm{ext}}$ adiabatically through the cylinder, which twists the boundary condition around its circumference~\cite{laughlin1981quantized}. Increasing the twist from $\Phi_{\mathrm{ext}}=0$ to $2\pi$ inserts one flux quantum and returns the Hamiltonian to a gauge-equivalent form. During this cycle, the Hall response transports charge along the cylinder, and the total amount of pumped charge allows us to access the Hall conductance of the ground state. In iDMRG, we compute the pumped charge through the mean charge accumulated on the left side of the cut
$\langle Q_L\rangle=\sum_\alpha p_\alpha q_\alpha$, where $p_\alpha$ are the Schmidt weights and $q_\alpha$ the corresponding charge,
and subtract the zero-flux value to obtain the pumped charge
$\Delta Q_L(\Phi_{\mathrm{ext}})=\langle Q_L\rangle_\Phi-\langle Q_L\rangle_0$~\cite{zaletel2014flux,Grushin2015}. A $|C|=1$ Chern insulator has Hall conductance $\sigma_{xy} = \pm e^2/h$, which implies it should pump one unit of charge per flux quantum in the adiabatic limit. We use this response to validate candidates selected by the entanglement-spectrum loss.

The concrete Hamiltonian we study is a generalization of the Haldane model~\cite{Haldane1988}.
We consider spinless fermions hopping on the honeycomb lattice, with Hamiltonian
\begin{equation}
\begin{split}
&H = H_{\mathrm{kin}} + H_{\mathrm{int}}, \\
&H_{\mathrm{kin}} =\sum_{\langle i,j\rangle} t_{1} e^{i\nu^{(1)}_{ij}\phi_1} c_{i}^{\dagger}c^{\phantom{}}_{j} + h.c. 
+ \sum_{\langle\langle i,j\rangle\rangle}t_{2} e^{i \nu^{(2)}_{ij}\phi_2} c_{i}^{\dagger}c^{\phantom{}}_{j} + h.c. 
\\ &+ \sum_{\langle\langle\langle i,j\rangle\rangle\rangle}t_{3} c_{i}^{\dagger}c^{\phantom{}}_{j} + h.c.
+ \sum_i M s_i \,n_i, \\
&H_{\mathrm{int}} = V_{1}\sum_{\langle i,j\rangle}\!n^{\phantom{}}_{i}\,n^{\phantom{}}_{j}\! + V_{2}\sum_{\langle\langle i,j\rangle\rangle}\!n^{\phantom{}}_{i}\,n^{\phantom{}}_{j}\,,
\end{split}
\end{equation}
where $c^{\phantom{}}_i\, (c_i^\dag)$ is the fermion annihilation (creation) operator at site $i$ and $n^{\phantom{}}_i = c_i^\dag c^{\phantom{}}_i$ is the density operator.
The first-, second- and third-neighbor sites are represented by $\langle i,j\rangle, \langle\langle i,j\rangle\rangle, \langle\langle\langle i,j\rangle\rangle\rangle$.
$t_i$ and $\phi_i$ parameterize the absolute value and phase of the $i$-th neighbor hopping, and we take the third-neighbor hopping to be purely real $\phi_3 = 0$ since only $\phi_1 - \phi_3$ is gauge-invariant; $\nu^{(k)}_{ij}=-\nu^{(k)}_{ji}=\pm 1$ encodes a chosen chirality for the hoppings, as shown in \cref{fig:ci}a.
$M$ is a mass term, with $s_i = \pm 1$ having opposite sign for each sublattice.
Interactions are included through two-body first- and second-neighbor density-density terms with strength $V_1$ and $V_2$, respectively.
Throughout, we set $t_1=-1$ to fix the energy scale, yielding a seven-dimensional search parameter space $\mathbf p=(\phi_1,t_2,\phi_2,t_3,M,V_1,V_2)$ [\cref{fig:ci}a].

We work at one fermion per honeycomb unit cell, corresponding to a filled lower band in the non-interacting limit. We use a cylinder geometry with circumference $L_y=6$, and the MPS unit cell contains one ring along the cylinder axis $L_x = 1$. In the filled-band limit, each transverse momentum $k_y=0,\ldots,5$ is occupied once, so we expect the ground state to have total momentum $K_y=\sum_{k_y=0}^{5}k_y=3\pmod{6}$, independently of whether the occupied band is trivial or topological. Therefore, we restrict the search to $K_y=3$, even if the overall ground state may not always be in that sector due to interactions. We use a maximum bond dimension $\chi=200$ and include the first four multiplet counts $1,1,2,3$, in the count loss, thereby setting $k_y^{\mathrm{max}} = 3$ and $\mathcal{N}_{\mathrm {count}} = 2$.

\cref{fig:ci} summarizes our results for a representative target-phase optimization run. We initialize the search at $\mathbf p^0=(0, 1, 0, 0, 4, 0.25, 0)$. At this point the hopping amplitudes are real, so the Hamiltonian preserves time-reversal symmetry. The large staggered potential $M$ compared to the interaction strength favors occupation of the lower-energy sublattice, leading to a band insulator as the ground state. Correspondingly, the initial entanglement spectrum has a single low-lying level well separated from the rest [\cref{fig:ci}c], consistent with a ground state adiabatically connected to a product state, which factorizes across the cut and has only one nonzero Schmidt value.

At the fourth evaluation, the iDMRG calculation fails to converge and is assigned $\mathcal L=1$. The next proposal moves to a substantially larger staggered mass and converges [\cref{fig:ci}b], illustrating how the penalty can steer the search away from regions where the ground state is difficult to resolve. After six iterations, the loss reaches a small value $\mathcal L \approx 6.8\times10^{-3}$, at which point we terminate the optimization.
We then confirm the nature of the ground state by performing iDMRG calculations at larger bond dimensions $\chi=400$. We find that the ground state is indeed in $K_y=3$, and that its low-lying entanglement spectrum displays the expected count $1,1,2,3,5,7$, even extending beyond the counts imposed during optimization [\cref{fig:ci}d]. Finally, charge pumping calculations confirm the finite Hall conductance: inserting one flux quantum gives pumped charge $\Delta Q\approx 0.98$, close to the unit charge pumped from right to left expected for a Hall conductance of $-e^2/h$ [\cref{fig:ci}e]. Together, these calculations support the identification of an interacting integer Chern insulator through target-phase optimization.

\section{Fractional Chern insulators in the extended Haldane model}
\label{sec:fractional-chern-insulator}

Having established that target-phase optimization can locate an integer Chern insulator, we now turn to the more challenging problem of finding fractional Chern insulators (FCIs), which have recently been observed in twisted bilayer $\mathrm{MoTe}_2$~\cite{cai2023signatures,zeng2023thermodynamic,park2023observation,xu2023observation} and in multilayer graphene~\cite{lu2024fractional}. The usual route to an FCI is to partially fill a nearly flat Chern band, so that interactions dominate the bandwidth~\cite{tang2011high,sun2011nearly,neupert2011fractional,sheng2011fractional,regnault2011fractional}. For a Laughlin state, it is also favorable for the band's quantum geometry to resemble certain aspects of the lowest Landau level~\cite{bergholtz2013flat,parameswaran2013fractional,liu2023recent,roy2014geometry,jackson2015geometric,lee2017engineering,ledwith2020fractional,ozawa2021relations,mera2021kahler,wang2021exact,varjas2022constant,ledwith2023vortexability,estienne2023curved,okuma2024vortex,fujimoto2025higher}. These conditions are intuitive heuristics, but they can sometimes fail: numerical studies have found FCIs in topologically trivial bands~\cite{simon2015zero,lin2025isolated,liu2026topological,liu2026finite,zhou2026mixedvalence} and in Chern bands with quantum geometry far from that of Landau levels~\cite{fonseca2026gradientbasedsearchquantumphases,zhang2026agentic}. At partial filling, FCIs also energetically compete with phases such as Fermi liquids and commensurate charge-density waves~\cite{bergholtz2013flat,liu2023recent}. Finding an FCI therefore provides a more demanding test of target-phase optimization in iDMRG.

We work at filling $1/3$ of the lower band, corresponding to filling $1/6$ per site on the honeycomb lattice. At this filling the target phase is the fermionic Laughlin state~\cite{laughlin1983anomalous,liu2013adiabatic,Grushin2015}. Its edge is described by a single chiral boson, giving the same fixed-charge multiplicities $n_{k_y}=1,1,2,3,5,7,\ldots$ as in the case of the $|C|=1$ integer Chern insulator. These phases can be distinguished instead by their charge response: upon insertion of one flux quantum, a Laughlin FCI pumps a charge of magnitude $1/3$, corresponding to Hall conductivity $\sigma_{xy} = \pm  e^2/3h$~\cite{niu1985quantized,Grushin2015}. We use the same extended Haldane Hamiltonian as before, with $L_x=1$, $L_y=6$, and a maximum bond dimension $\chi=200$ during the search. We include the first five multiplet counts, $1,1,2,3,5$, in the count loss, so $k_y^{\mathrm{max}} = 4$ and $\mathcal{N}_{\mathrm {count}} = 3$.

To choose a momentum sector for the search, we use the thin-torus limit of the Laughlin state, where the three ground states are represented by translations of the occupation pattern with one fermion in every three consecutive orbitals~\cite{bergholtz2008tao}. For $L_y = 6$ there are two fermions per MPS unit cell, for which the root occupation patterns $100100$, $010010$ and $001001$ yield total momenta $K_y=3,5,1$, respectively, which are the sectors where one expects to find Laughlin states. Without loss of generality, we therefore use $K_y=1$ for the search and compare all six momentum sectors when validating candidates.

\begin{figure}[t]
    \centering
    \includegraphics[width=\columnwidth]{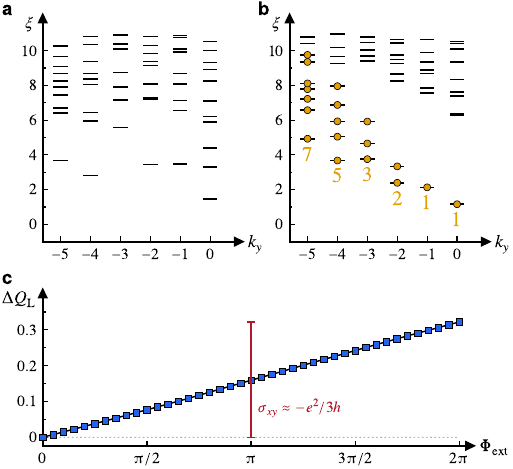}
    \caption{
        Target-phase optimization for fractional Chern insulators.
        (a) Entanglement spectrum at initial point $\mathbf{p}^0 = (\phi_1,t_2,\phi_2,t_3,M,V_1,V_2)
        = (1.18, 1.22, 3.00, -1.08, 1.04, 1.00, 1.09)$.
        (b) Entanglement spectrum at final point $\mathbf{p}^{178} = (0.38,0.34,1.28,0.26,-0.03,0.63,0.15)$. Expected chiral boson counts are indicated in orange.
        (c) Pumped charge $\Delta Q_L$ as a function of adiabatically threaded flux $\Phi_{\mathrm{ext}}$.
    }
    \label{fig:fci}
\end{figure}

\cref{fig:fci} shows data for a representative run. 
At the initial point $\mathbf p^0$, the entanglement spectrum shows no clear chirality nor well-separated multiplets [\cref{fig:fci}(a)]. After 178 iterations of target-phase optimization, the search finds a point with $\mathcal L\approx 0.089$. 
At $\chi=400$, we first confirm that the ground states in $K_y = 1, 3, 5$ are nearly degenerate, consistent with the expected threefold ground-state degeneracy.
The low-lying entanglement levels of the $K_y = 1$ ground state form a branch propagating with negative chirality, with clear low-lying multiplets with expected counts for a chiral boson [\cref{fig:fci}(b)].  
Finally, threading one flux quantum gives $\Delta Q_L \approx +0.322$, corresponding to a nearly quantized Hall conductance of $-e^2/3h$ [\cref{fig:fci}(c)]. The low-lying edge structure and fractional pump together identify this state as a Laughlin FCI.

The example above shows that, in principle, FCIs can be targeted via our optimization scheme, but it does not establish a speed-up compared to grid search.
In the Supplemental Material, we more thoroughly compare the two, using different initialization points for optimization and a dense grid in the seven-dimensional parameter space. Among runs that locate a validated FCI, we find that the first such point is reached in a few hundred iDMRG evaluations on average, compared to thousands of iDMRG calculations needed to find an FCI through grid search. This corresponds to a reduction of iDMRG calculations by one to two orders of magnitude, positioning target-phase optimization as an efficient scheme for phase search.

\section{Conclusions}

In this work, we have proposed an inverse design strategy for quantum phases by constructing and minimizing entanglement-based loss functions. Focusing on chiral topological phases, we have constructed loss functions which select spectra whose low-lying levels are chiral and form multiplets with the counting expected from the edge theory of the target phase. We then showed that this loss can be successfully optimized through gradient-free optimization to search for the phase of interest.
As our two examples, we apply this numerical method to a simple high-dimensional lattice model, which we use to locate integer and fractional Chern insulators at different fillings more efficiently than dense grid search.

An immediate extension of our approach is to target more delicate chiral phases, including non-Abelian fractional quantum Hall states, chiral spin liquids and Hall crystals~\cite{li2008entanglement,mong2017fibonacci,bauer2014chiral,szasz2020chiral,halperin1986compatibility,tesanovic1989hall,dong2024anomalous,soejima2024anomalous}, for which there are far fewer known microscopic models, especially in realistic settings. 
More broadly, a crucial question is how to construct losses for the broad range of phases for which chiral edge counting does not provide an appropriate diagnostic, such as gapped symmetry-broken phases, non-chiral topological orders and gapless phases.

Finally, our approach presupposes knowledge of the edge theory of a phase to allow for targeting phases.
A crucial theoretical question is what is the minimal data needed to appropriately characterize a generic phase of matter; identifying this not only would allow for a generalization of target-phase optimization, but also advance unsupervised and autonomous algorithms for quantum phase discovery~\cite{vannieuwenburg2017confusion,zhou2026autonomous, liu2026certified}.

\section{Acknowledgments}
We thank Patrick Ledwith and Daniel Parker for stimulating discussions.
Numerical calculations were performed using the TeNPy library~\cite{tenpy2024}, for which we thank its contributors.
G.-D.W. acknowledges financial support from the Swiss-European Mobility Programme (SEMP).
A.G.F. and M.S. acknowledge support from the National Science Foundation under Cooperative Agreement PHY-2019786 (The NSF AI Institute for Artificial Intelligence and Fundamental Interactions).
M.S.\ acknowledges support from the U.S.\ Office of Naval Research (ONR) Multidisciplinary University Research Initiative (MURI) under Grant No.\ N00014-20-1-2325 on Robust Photonic Materials with Higher-Order Topological Protection.
This material is based upon work also supported in part by the U.S.\ Army Research Office through the Institute for Soldier Nanotechnologies at MIT, under Collaborative Agreement Number W911NF-23-2-0121.
T.W. acknowledges support from the Harvard Quantum Initiative Fellowship, the Simons Collaboration on Ultra-Quantum Matter, which is a grant from the Simons Foundation (Grant No. 651440), and the U.S. Department of Energy, Office of Basic Energy Sciences, under Grant No. DE-FG02-03ER46076.
The MIT SuperCloud and Lincoln Laboratory Supercomputing Center provided computing resources that contributed to the results reported in this work. 
We acknowledge Codex, Claude Code and GPT $\leq 6$ for coding and partial writing assistance, and for assembling parts of some figures. The authors take full responsibility for the
manuscript’s content, results, and conclusions.

\bibliography{references}
\end{document}

%% file: main-setup.tex
\usepackage[utf8]{inputenc}
\usepackage[english]{babel}

\usepackage{microtype} 
\usepackage{xspace} 

\usepackage{txfonts}  
\usepackage{txfontsb} 

\usepackage{bm} 

\usepackage{xcolor}
\usepackage[]{graphicx} 
\graphicspath{{figs/}}

\usepackage[]{booktabs}
\usepackage{array}
\usepackage{layouts}
\usepackage{multirow}

\usepackage{enumerate}
\usepackage[inline]{enumitem}

\usepackage{xr}
\makeatletter
\newcommand*{\addFileDependency}[1]{
  \typeout{(#1)}
  \@addtofilelist{#1}
  \IfFileExists{#1}{}{\typeout{No file #1.}}
}
\makeatother

\usepackage{hyperref}
\hypersetup{colorlinks,
	linkcolor={blue!75!black!80!yellow},
	citecolor={blue!75!black!80!yellow},
	urlcolor={blue!75!black!80!yellow}
}

\usepackage[capitalize,nameinlink]{cleveref}

\crefname{subequations}{Eqs.}{Eqs.} 
\Crefname{subequations}{Eqs.}{Eqs.}
\crefformat{subequations}{#2Eqs.~(#1)#3}
\Crefformat{subequations}{#2Eqs.~(#1)#3}
\crefname{page}{p.}{p.} 
\crefname{table}{Table}{Tables}
\crefname{figure}{Figure}{Figures}
\crefname{section}{Section}{Sections}

\usepackage{placeins}

\usepackage{siunitx}
\DeclareSIUnit[number-unit-product = ]\percent{\char`\%} 

\usepackage[centering,hmargin=18mm,tmargin=29.4mm,bmargin=24mm]{geometry}

\usepackage{soul}

\usepackage{textcomp} 
\usepackage{xifthen}
\usepackage{etoolbox}
\newboolean{togglecomments}
\newboolean{toggletodos}
\newboolean{togglechanges}

\setboolean{togglecomments}{true}
\setboolean{toggletodos}{true}
\setboolean{togglechanges}{false} 

\newcommand{\textblacksquare}{$\blacksquare$}
\newcommand{\todo}[1]{\ifbool{toggletodos}%
	{\textcolor{green!60!black}{\small\textsf{{}\textsuperscript{\textsc{\textsf{todo}}}}[\ignorespaces#1]}} 
	{}}     
\newcommand{\comment}[2]{\ifbool{togglecomments}%
		{\textcolor{blue!70!black}{\small\sf\textsuperscript{\textsc{\textsf{\ignorespaces#1}}}[\ignorespaces#2]}} 
		{}}     

\newcommand{\commentAGF}[1]{\ifbool{togglecomments}%
		{\textcolor{red!70!black}{\small\sf\textsuperscript{\textsc{\textsf{\ignorespaces AGF}}}[\ignorespaces#1]}} 
		{}}     

\newcommand{\commentGDW}[1]{\ifbool{togglecomments}%
		{\textcolor{blue!70!black}{\small\sf\textsuperscript{\textsc{\textsf{\ignorespaces GDW}}}[\ignorespaces#1]}} 
		{}}     

\newcommand{\reply}[2]{\ifbool{togglecomments}%
		{\textcolor{red!70!black}{\small\sf\textsuperscript{\textsc{\textsf{\ignorespaces#1}}}[\ignorespaces#2]}} 
		{}} 
        
\newcommand{\swap}[2]{\ifbool{togglechanges}
	{\ignorespaces#2}  
	{\textcolor{red!70!black}{[\ignorespaces#1]}\textrightarrow{}\textcolor{green!50!black}{[\ignorespaces#2]}}}
\newcommand{\remove}[1]{\ifbool{togglechanges}
	{}    
	{\textcolor{red!70!black}{\ignorespaces#1}}}
\newcommand{\inset}[1]{\ifbool{togglechanges}
	{\ignorespaces#1}  
	{\textcolor{green!50!black}{\ignorespaces#1}}}

\newcommand{\citeremind}[1]{%
	[\textcolor{blue!75!black!80!yellow}{\textblacksquare%
		\ifthenelse{\isempty{#1}}{}{\textsuperscript{\tiny\textsf{\ignorespaces#1}}}%
	}]\xspace}

\input{commands.tex}

\makeatletter
\newcommand{\raisemath}[1]{\mathpalette{\raisem@th{#1}}}
\newcommand{\raisem@th}[3]{\raisebox{#1}{$#2#3$}}
\makeatother

\renewcommand{\paragraph}[1]{\vskip 1ex\noindent\textbf{#1.}~}

\usepackage{braket}
\usepackage[eulergreek]{sansmath}
\makeatletter
\renewcommand\@make@capt@title[2]{%
    \@ifx@empty\float@link{\@firstofone}{\expandafter\href\expandafter{\float@link}}%
    \sisetup{math-sf=\textsf}%
    \sansmath\sffamily\textbf{#1\@caption@fignum@sep}#2 
}%

\makeatother


%% file: commands.tex
\newcommand{\ie}{i.e.,\@\xspace} 

\newcommand{\appropto}{\mathrel{\vcenter{
			\offinterlineskip\halign{\hfil$##$\cr
				\propto\cr\noalign{\kern.2pt}\sim\cr\noalign{\kern-2.5pt}}}}}

\DeclareFontFamily{U}{mathx}{\hyphenchar\font45}
\DeclareFontShape{U}{mathx}{m}{n}{<5> <6> <7> <8> <9> <10>
                                  <10.95> <12> <14.4> <17.28> <20.74> <24.88>
                                  mathx10}{}
\DeclareSymbolFont{mathx}{U}{mathx}{m}{n}
\DeclareFontSubstitution{U}{mathx}{m}{n}

%% file: main_AGF.bbl
\begin{thebibliography}{82}%
\makeatletter
\providecommand \@ifxundefined [1]{%
 \@ifx{#1\undefined}
}%
\providecommand \@ifnum [1]{%
 \ifnum #1\expandafter \@firstoftwo
 \else \expandafter \@secondoftwo
 \fi
}%
\providecommand \@ifx [1]{%
 \ifx #1\expandafter \@firstoftwo
 \else \expandafter \@secondoftwo
 \fi
}%
\providecommand \natexlab [1]{#1}%
\providecommand \enquote  [1]{``#1''}%
\providecommand \bibnamefont  [1]{#1}%
\providecommand \bibfnamefont [1]{#1}%
\providecommand \citenamefont [1]{#1}%
\providecommand \href@noop [0]{\@secondoftwo}%
\providecommand \href [0]{\begingroup \@sanitize@url \@href}%
\providecommand \@href[1]{\@@startlink{#1}\@@href}%
\providecommand \@@href[1]{\endgroup#1\@@endlink}%
\providecommand \@sanitize@url [0]{\catcode `\\12\catcode `\$12\catcode `\&12\catcode `\#12\catcode `\^12\catcode `\_12\catcode `\%12\relax}%
\providecommand \@@startlink[1]{}%
\providecommand \@@endlink[0]{}%
\providecommand \url  [0]{\begingroup\@sanitize@url \@url }%
\providecommand \@url [1]{\endgroup\@href {#1}{\urlprefix }}%
\providecommand \urlprefix  [0]{URL }%
\providecommand \Eprint [0]{\href }%
\providecommand \doibase [0]{https://doi.org/}%
\providecommand \selectlanguage [0]{\@gobble}%
\providecommand \bibinfo  [0]{\@secondoftwo}%
\providecommand \bibfield  [0]{\@secondoftwo}%
\providecommand \translation [1]{[#1]}%
\providecommand \BibitemOpen [0]{}%
\providecommand \bibitemStop [0]{}%
\providecommand \bibitemNoStop [0]{.\EOS\space}%
\providecommand \EOS [0]{\spacefactor3000\relax}%
\providecommand \BibitemShut  [1]{\csname bibitem#1\endcsname}%
\let\auto@bib@innerbib\@empty
\bibitem [{\citenamefont {Chertkov}\ and\ \citenamefont {Clark}(2018)}]{chertkov2018computational}%
  \BibitemOpen
  \bibfield  {author} {\bibinfo {author} {\bibfnamefont {E.}~\bibnamefont {Chertkov}}\ and\ \bibinfo {author} {\bibfnamefont {B.~K.}\ \bibnamefont {Clark}},\ }\bibfield  {title} {\bibinfo {title} {Computational inverse method for constructing spaces of quantum models from wave functions},\ }\href {https://doi.org/10.1103/PhysRevX.8.031029} {\bibfield  {journal} {\bibinfo  {journal} {Phys. Rev. X}\ }\textbf {\bibinfo {volume} {8}},\ \bibinfo {pages} {031029} (\bibinfo {year} {2018})}\BibitemShut {NoStop}%
\bibitem [{\citenamefont {Pakrouski}(2020)}]{pakrouski2020automatic}%
  \BibitemOpen
  \bibfield  {author} {\bibinfo {author} {\bibfnamefont {K.}~\bibnamefont {Pakrouski}},\ }\bibfield  {title} {\bibinfo {title} {Automatic design of {Hamiltonians}},\ }\href {https://doi.org/10.22331/q-2020-09-02-315} {\bibfield  {journal} {\bibinfo  {journal} {Quantum}\ }\textbf {\bibinfo {volume} {4}},\ \bibinfo {pages} {315} (\bibinfo {year} {2020})}\BibitemShut {NoStop}%
\bibitem [{\citenamefont {Inui}\ and\ \citenamefont {Motome}(2023)}]{inui2023inverse}%
  \BibitemOpen
  \bibfield  {author} {\bibinfo {author} {\bibfnamefont {K.}~\bibnamefont {Inui}}\ and\ \bibinfo {author} {\bibfnamefont {Y.}~\bibnamefont {Motome}},\ }\bibfield  {title} {\bibinfo {title} {Inverse {Hamiltonian} design by automatic differentiation},\ }\href {https://doi.org/10.1038/s42005-023-01132-0} {\bibfield  {journal} {\bibinfo  {journal} {Commun. Phys.}\ }\textbf {\bibinfo {volume} {6}},\ \bibinfo {pages} {37} (\bibinfo {year} {2023})}\BibitemShut {NoStop}%
\bibitem [{\citenamefont {Greiter}\ \emph {et~al.}(2018)\citenamefont {Greiter}, \citenamefont {Schnells},\ and\ \citenamefont {Thomale}}]{greiter2018method}%
  \BibitemOpen
  \bibfield  {author} {\bibinfo {author} {\bibfnamefont {M.}~\bibnamefont {Greiter}}, \bibinfo {author} {\bibfnamefont {V.}~\bibnamefont {Schnells}},\ and\ \bibinfo {author} {\bibfnamefont {R.}~\bibnamefont {Thomale}},\ }\bibfield  {title} {\bibinfo {title} {Method to identify parent {Hamiltonians} for trial states},\ }\href {https://doi.org/10.1103/PhysRevB.98.081113} {\bibfield  {journal} {\bibinfo  {journal} {Phys. Rev. B}\ }\textbf {\bibinfo {volume} {98}},\ \bibinfo {pages} {081113} (\bibinfo {year} {2018})}\BibitemShut {NoStop}%
\bibitem [{\citenamefont {Fonseca}\ \emph {et~al.}(2026)\citenamefont {Fonseca}, \citenamefont {Wang}, \citenamefont {Vaidya}, \citenamefont {Ledwith}, \citenamefont {Vishwanath},\ and\ \citenamefont {Soljačić}}]{fonseca2026gradientbasedsearchquantumphases}%
  \BibitemOpen
  \bibfield  {author} {\bibinfo {author} {\bibfnamefont {A.~G.}\ \bibnamefont {Fonseca}}, \bibinfo {author} {\bibfnamefont {E.}~\bibnamefont {Wang}}, \bibinfo {author} {\bibfnamefont {S.}~\bibnamefont {Vaidya}}, \bibinfo {author} {\bibfnamefont {P.~J.}\ \bibnamefont {Ledwith}}, \bibinfo {author} {\bibfnamefont {A.}~\bibnamefont {Vishwanath}},\ and\ \bibinfo {author} {\bibfnamefont {M.}~\bibnamefont {Soljačić}},\ }\href {https://arxiv.org/abs/2509.10438} {\bibinfo {title} {Gradient-based inverse design of quantum phases}} (\bibinfo {year} {2026}),\ \Eprint {https://arxiv.org/abs/2509.10438} {arXiv:2509.10438} \BibitemShut {NoStop}%
\bibitem [{\citenamefont {Mora-Soto}\ \emph {et~al.}(2026)\citenamefont {Mora-Soto}, \citenamefont {Grossi~Fonseca}, \citenamefont {Perea-Causin}, \citenamefont {Liu}, \citenamefont {Bergholtz},\ and\ \citenamefont {Solja{\v c}i{\'c}}}]{morasoto2026readrezayi}%
  \BibitemOpen
  \bibfield  {author} {\bibinfo {author} {\bibfnamefont {R.}~\bibnamefont {Mora-Soto}}, \bibinfo {author} {\bibfnamefont {A.}~\bibnamefont {Grossi~Fonseca}}, \bibinfo {author} {\bibfnamefont {R.}~\bibnamefont {Perea-Causin}}, \bibinfo {author} {\bibfnamefont {H.}~\bibnamefont {Liu}}, \bibinfo {author} {\bibfnamefont {E.~J.}\ \bibnamefont {Bergholtz}},\ and\ \bibinfo {author} {\bibfnamefont {M.}~\bibnamefont {Solja{\v c}i{\'c}}},\ }\href@noop {} {\bibinfo {title} {{Read--Rezayi} fractional {Chern} insulators in modulated {Bernal} graphene}} (\bibinfo {year} {2026}),\ \Eprint {https://arxiv.org/abs/2609.31846} {arXiv:2609.31846 [cond-mat.str-el]} \BibitemShut {NoStop}%
\bibitem [{\citenamefont {Grossi~Fonseca}\ \emph {et~al.}(2026)\citenamefont {Grossi~Fonseca}, \citenamefont {Reddy}, \citenamefont {Abouelkomsan}, \citenamefont {Fu},\ and\ \citenamefont {Solja{\v c}i{\'c}}}]{fonseca2026zoology}%
  \BibitemOpen
  \bibfield  {author} {\bibinfo {author} {\bibfnamefont {A.}~\bibnamefont {Grossi~Fonseca}}, \bibinfo {author} {\bibfnamefont {A.}~\bibnamefont {Reddy}}, \bibinfo {author} {\bibfnamefont {A.}~\bibnamefont {Abouelkomsan}}, \bibinfo {author} {\bibfnamefont {L.}~\bibnamefont {Fu}},\ and\ \bibinfo {author} {\bibfnamefont {M.}~\bibnamefont {Solja{\v c}i{\'c}}},\ }\href@noop {} {\bibinfo {title} {Zoology of chiral superconductors in {Chern} bands}} (\bibinfo {year} {2026}),\ \Eprint {https://arxiv.org/abs/2609.31839} {arXiv:2609.31839 [cond-mat.str-el]} \BibitemShut {NoStop}%
\bibitem [{\citenamefont {White}(1992)}]{white1992density}%
  \BibitemOpen
  \bibfield  {author} {\bibinfo {author} {\bibfnamefont {S.~R.}\ \bibnamefont {White}},\ }\bibfield  {title} {\bibinfo {title} {Density matrix formulation for quantum renormalization groups},\ }\href {https://doi.org/10.1103/PhysRevLett.69.2863} {\bibfield  {journal} {\bibinfo  {journal} {Physical Review Letters}\ }\textbf {\bibinfo {volume} {69}},\ \bibinfo {pages} {2863} (\bibinfo {year} {1992})}\BibitemShut {NoStop}%
\bibitem [{\citenamefont {Schollw{\"o}ck}(2011)}]{schollwock2011density}%
  \BibitemOpen
  \bibfield  {author} {\bibinfo {author} {\bibfnamefont {U.}~\bibnamefont {Schollw{\"o}ck}},\ }\bibfield  {title} {\bibinfo {title} {The density-matrix renormalization group in the age of matrix product states},\ }\href {https://doi.org/10.1016/j.aop.2010.09.012} {\bibfield  {journal} {\bibinfo  {journal} {Annals of Physics}\ }\textbf {\bibinfo {volume} {326}},\ \bibinfo {pages} {96} (\bibinfo {year} {2011})}\BibitemShut {NoStop}%
\bibitem [{\citenamefont {McCulloch}(2008)}]{mcculloch2008infinite}%
  \BibitemOpen
  \bibfield  {author} {\bibinfo {author} {\bibfnamefont {I.~P.}\ \bibnamefont {McCulloch}},\ }\href {https://arxiv.org/abs/0804.2509} {\bibinfo {title} {Infinite size density matrix renormalization group, revisited}} (\bibinfo {year} {2008}),\ \Eprint {https://arxiv.org/abs/0804.2509} {arXiv:0804.2509 [cond-mat.str-el]} \BibitemShut {NoStop}%
\bibitem [{\citenamefont {Cincio}\ and\ \citenamefont {Vidal}(2013)}]{cincio2013characterizing}%
  \BibitemOpen
  \bibfield  {author} {\bibinfo {author} {\bibfnamefont {{\L}.}~\bibnamefont {Cincio}}\ and\ \bibinfo {author} {\bibfnamefont {G.}~\bibnamefont {Vidal}},\ }\bibfield  {title} {\bibinfo {title} {Characterizing topological order by studying the ground states on an infinite cylinder},\ }\href {https://doi.org/10.1103/PhysRevLett.110.067208} {\bibfield  {journal} {\bibinfo  {journal} {Phys. Rev. Lett.}\ }\textbf {\bibinfo {volume} {110}},\ \bibinfo {pages} {067208} (\bibinfo {year} {2013})}\BibitemShut {NoStop}%
\bibitem [{\citenamefont {Zaletel}\ \emph {et~al.}(2013)\citenamefont {Zaletel}, \citenamefont {Mong},\ and\ \citenamefont {Pollmann}}]{zaletel2013topological}%
  \BibitemOpen
  \bibfield  {author} {\bibinfo {author} {\bibfnamefont {M.~P.}\ \bibnamefont {Zaletel}}, \bibinfo {author} {\bibfnamefont {R.~S.~K.}\ \bibnamefont {Mong}},\ and\ \bibinfo {author} {\bibfnamefont {F.}~\bibnamefont {Pollmann}},\ }\bibfield  {title} {\bibinfo {title} {Topological characterization of fractional quantum hall ground states from microscopic hamiltonians},\ }\href {https://doi.org/10.1103/PhysRevLett.110.236801} {\bibfield  {journal} {\bibinfo  {journal} {Phys. Rev. Lett.}\ }\textbf {\bibinfo {volume} {110}},\ \bibinfo {pages} {236801} (\bibinfo {year} {2013})}\BibitemShut {NoStop}%
\bibitem [{\citenamefont {Motruk}\ \emph {et~al.}(2016)\citenamefont {Motruk}, \citenamefont {Zaletel}, \citenamefont {Mong},\ and\ \citenamefont {Pollmann}}]{motruk2016density}%
  \BibitemOpen
  \bibfield  {author} {\bibinfo {author} {\bibfnamefont {J.}~\bibnamefont {Motruk}}, \bibinfo {author} {\bibfnamefont {M.~P.}\ \bibnamefont {Zaletel}}, \bibinfo {author} {\bibfnamefont {R.~S.~K.}\ \bibnamefont {Mong}},\ and\ \bibinfo {author} {\bibfnamefont {F.}~\bibnamefont {Pollmann}},\ }\bibfield  {title} {\bibinfo {title} {Density matrix renormalization group on a cylinder in mixed real and momentum space},\ }\href {https://doi.org/10.1103/PhysRevB.93.155139} {\bibfield  {journal} {\bibinfo  {journal} {Phys. Rev. B}\ }\textbf {\bibinfo {volume} {93}},\ \bibinfo {pages} {155139} (\bibinfo {year} {2016})}\BibitemShut {NoStop}%
\bibitem [{\citenamefont {Li}\ and\ \citenamefont {Haldane}(2008)}]{li2008entanglement}%
  \BibitemOpen
  \bibfield  {author} {\bibinfo {author} {\bibfnamefont {H.}~\bibnamefont {Li}}\ and\ \bibinfo {author} {\bibfnamefont {F.~D.~M.}\ \bibnamefont {Haldane}},\ }\bibfield  {title} {\bibinfo {title} {Entanglement spectrum as a generalization of entanglement entropy: Identification of topological order in non-abelian fractional quantum hall effect states},\ }\href {https://doi.org/10.1103/PhysRevLett.101.010504} {\bibfield  {journal} {\bibinfo  {journal} {Physical Review Letters}\ }\textbf {\bibinfo {volume} {101}},\ \bibinfo {pages} {010504} (\bibinfo {year} {2008})}\BibitemShut {NoStop}%
\bibitem [{\citenamefont {Kolley}\ \emph {et~al.}(2013)\citenamefont {Kolley}, \citenamefont {Depenbrock}, \citenamefont {McCulloch}, \citenamefont {Schollw{\"o}ck},\ and\ \citenamefont {Alba}}]{kolley2013entanglement}%
  \BibitemOpen
  \bibfield  {author} {\bibinfo {author} {\bibfnamefont {F.}~\bibnamefont {Kolley}}, \bibinfo {author} {\bibfnamefont {S.}~\bibnamefont {Depenbrock}}, \bibinfo {author} {\bibfnamefont {I.~P.}\ \bibnamefont {McCulloch}}, \bibinfo {author} {\bibfnamefont {U.}~\bibnamefont {Schollw{\"o}ck}},\ and\ \bibinfo {author} {\bibfnamefont {V.}~\bibnamefont {Alba}},\ }\bibfield  {title} {\bibinfo {title} {Entanglement spectroscopy of {SU(2)}-broken phases in two dimensions},\ }\href {https://doi.org/10.1103/PhysRevB.88.144426} {\bibfield  {journal} {\bibinfo  {journal} {Physical Review B}\ }\textbf {\bibinfo {volume} {88}},\ \bibinfo {pages} {144426} (\bibinfo {year} {2013})}\BibitemShut {NoStop}%
\bibitem [{\citenamefont {Alba}\ \emph {et~al.}(2013)\citenamefont {Alba}, \citenamefont {Haque},\ and\ \citenamefont {L{\"a}uchli}}]{PhysRevLett.110.260403}%
  \BibitemOpen
  \bibfield  {author} {\bibinfo {author} {\bibfnamefont {V.}~\bibnamefont {Alba}}, \bibinfo {author} {\bibfnamefont {M.}~\bibnamefont {Haque}},\ and\ \bibinfo {author} {\bibfnamefont {A.~M.}\ \bibnamefont {L{\"a}uchli}},\ }\bibfield  {title} {\bibinfo {title} {Entanglement spectrum of the two-dimensional bose-hubbard model},\ }\href {https://doi.org/10.1103/PhysRevLett.110.260403} {\bibfield  {journal} {\bibinfo  {journal} {Phys. Rev. Lett.}\ }\textbf {\bibinfo {volume} {110}},\ \bibinfo {pages} {260403} (\bibinfo {year} {2013})}\BibitemShut {NoStop}%
\bibitem [{\citenamefont {L{\"a}uchli}(2013)}]{lauchli2013operator}%
  \BibitemOpen
  \bibfield  {author} {\bibinfo {author} {\bibfnamefont {A.~M.}\ \bibnamefont {L{\"a}uchli}},\ }\href {https://arxiv.org/abs/1303.0741} {\bibinfo {title} {Operator content of real-space entanglement spectra at conformal critical points}} (\bibinfo {year} {2013}),\ \Eprint {https://arxiv.org/abs/1303.0741} {arXiv:1303.0741 [cond-mat.stat-mech]} \BibitemShut {NoStop}%
\bibitem [{\citenamefont {Huang}\ \emph {et~al.}(2024)\citenamefont {Huang}, \citenamefont {Zhang}, \citenamefont {L{\"a}uchli}, \citenamefont {Haegeman}, \citenamefont {Verstraete},\ and\ \citenamefont {Vanderstraeten}}]{huang2024emergent}%
  \BibitemOpen
  \bibfield  {author} {\bibinfo {author} {\bibfnamefont {R.-Z.}\ \bibnamefont {Huang}}, \bibinfo {author} {\bibfnamefont {L.}~\bibnamefont {Zhang}}, \bibinfo {author} {\bibfnamefont {A.~M.}\ \bibnamefont {L{\"a}uchli}}, \bibinfo {author} {\bibfnamefont {J.}~\bibnamefont {Haegeman}}, \bibinfo {author} {\bibfnamefont {F.}~\bibnamefont {Verstraete}},\ and\ \bibinfo {author} {\bibfnamefont {L.}~\bibnamefont {Vanderstraeten}},\ }\bibfield  {title} {\bibinfo {title} {Emergent conformal boundaries from finite-entanglement scaling in matrix product states},\ }\href {https://doi.org/10.1103/PhysRevLett.132.086503} {\bibfield  {journal} {\bibinfo  {journal} {Physical Review Letters}\ }\textbf {\bibinfo {volume} {132}},\ \bibinfo {pages} {086503} (\bibinfo {year} {2024})}\BibitemShut {NoStop}%
\bibitem [{\citenamefont {Pollmann}\ \emph {et~al.}(2010)\citenamefont {Pollmann}, \citenamefont {Turner}, \citenamefont {Berg},\ and\ \citenamefont {Oshikawa}}]{pollmann2010entanglement}%
  \BibitemOpen
  \bibfield  {author} {\bibinfo {author} {\bibfnamefont {F.}~\bibnamefont {Pollmann}}, \bibinfo {author} {\bibfnamefont {A.~M.}\ \bibnamefont {Turner}}, \bibinfo {author} {\bibfnamefont {E.}~\bibnamefont {Berg}},\ and\ \bibinfo {author} {\bibfnamefont {M.}~\bibnamefont {Oshikawa}},\ }\bibfield  {title} {\bibinfo {title} {Entanglement spectrum of a topological phase in one dimension},\ }\href {https://doi.org/10.1103/PhysRevB.81.064439} {\bibfield  {journal} {\bibinfo  {journal} {Physical Review B}\ }\textbf {\bibinfo {volume} {81}},\ \bibinfo {pages} {064439} (\bibinfo {year} {2010})}\BibitemShut {NoStop}%
\bibitem [{\citenamefont {Hughes}\ \emph {et~al.}(2011)\citenamefont {Hughes}, \citenamefont {Prodan},\ and\ \citenamefont {Bernevig}}]{hughes2011inversion}%
  \BibitemOpen
  \bibfield  {author} {\bibinfo {author} {\bibfnamefont {T.~L.}\ \bibnamefont {Hughes}}, \bibinfo {author} {\bibfnamefont {E.}~\bibnamefont {Prodan}},\ and\ \bibinfo {author} {\bibfnamefont {B.~A.}\ \bibnamefont {Bernevig}},\ }\bibfield  {title} {\bibinfo {title} {Inversion-symmetric topological insulators},\ }\href {https://doi.org/10.1103/PhysRevB.83.245132} {\bibfield  {journal} {\bibinfo  {journal} {Physical Review B}\ }\textbf {\bibinfo {volume} {83}},\ \bibinfo {pages} {245132} (\bibinfo {year} {2011})}\BibitemShut {NoStop}%
\bibitem [{\citenamefont {Turner}\ \emph {et~al.}(2011)\citenamefont {Turner}, \citenamefont {Pollmann},\ and\ \citenamefont {Berg}}]{turner2011topological}%
  \BibitemOpen
  \bibfield  {author} {\bibinfo {author} {\bibfnamefont {A.~M.}\ \bibnamefont {Turner}}, \bibinfo {author} {\bibfnamefont {F.}~\bibnamefont {Pollmann}},\ and\ \bibinfo {author} {\bibfnamefont {E.}~\bibnamefont {Berg}},\ }\bibfield  {title} {\bibinfo {title} {Topological phases of one-dimensional fermions: An entanglement point of view},\ }\href {https://doi.org/10.1103/PhysRevB.83.075102} {\bibfield  {journal} {\bibinfo  {journal} {Physical Review B}\ }\textbf {\bibinfo {volume} {83}},\ \bibinfo {pages} {075102} (\bibinfo {year} {2011})}\BibitemShut {NoStop}%
\bibitem [{\citenamefont {Schuch}\ \emph {et~al.}(2013)\citenamefont {Schuch}, \citenamefont {Poilblanc}, \citenamefont {Cirac},\ and\ \citenamefont {P{\'e}rez-Garc{\'i}a}}]{schuch2013topological}%
  \BibitemOpen
  \bibfield  {author} {\bibinfo {author} {\bibfnamefont {N.}~\bibnamefont {Schuch}}, \bibinfo {author} {\bibfnamefont {D.}~\bibnamefont {Poilblanc}}, \bibinfo {author} {\bibfnamefont {J.~I.}\ \bibnamefont {Cirac}},\ and\ \bibinfo {author} {\bibfnamefont {D.}~\bibnamefont {P{\'e}rez-Garc{\'i}a}},\ }\bibfield  {title} {\bibinfo {title} {Topological order in {PEPS}: Transfer operator and boundary hamiltonians},\ }\href {https://doi.org/10.1103/PhysRevLett.111.090501} {\bibfield  {journal} {\bibinfo  {journal} {Physical Review Letters}\ }\textbf {\bibinfo {volume} {111}},\ \bibinfo {pages} {090501} (\bibinfo {year} {2013})}\BibitemShut {NoStop}%
\bibitem [{\citenamefont {Bauer}\ \emph {et~al.}(2014)\citenamefont {Bauer}, \citenamefont {Cincio}, \citenamefont {Keller}, \citenamefont {Dolfi}, \citenamefont {Vidal}, \citenamefont {Trebst},\ and\ \citenamefont {Ludwig}}]{bauer2014chiral}%
  \BibitemOpen
  \bibfield  {author} {\bibinfo {author} {\bibfnamefont {B.}~\bibnamefont {Bauer}}, \bibinfo {author} {\bibfnamefont {L.}~\bibnamefont {Cincio}}, \bibinfo {author} {\bibfnamefont {B.~P.}\ \bibnamefont {Keller}}, \bibinfo {author} {\bibfnamefont {M.}~\bibnamefont {Dolfi}}, \bibinfo {author} {\bibfnamefont {G.}~\bibnamefont {Vidal}}, \bibinfo {author} {\bibfnamefont {S.}~\bibnamefont {Trebst}},\ and\ \bibinfo {author} {\bibfnamefont {A.~W.~W.}\ \bibnamefont {Ludwig}},\ }\bibfield  {title} {\bibinfo {title} {Chiral spin liquid and emergent anyons in a {Kagome} lattice {Mott} insulator},\ }\href {https://doi.org/10.1038/ncomms6137} {\bibfield  {journal} {\bibinfo  {journal} {Nature Communications}\ }\textbf {\bibinfo {volume} {5}},\ \bibinfo {pages} {5137} (\bibinfo {year} {2014})}\BibitemShut {NoStop}%
\bibitem [{\citenamefont {Szasz}\ \emph {et~al.}(2020)\citenamefont {Szasz}, \citenamefont {Motruk}, \citenamefont {Zaletel},\ and\ \citenamefont {Moore}}]{szasz2020chiral}%
  \BibitemOpen
  \bibfield  {author} {\bibinfo {author} {\bibfnamefont {A.}~\bibnamefont {Szasz}}, \bibinfo {author} {\bibfnamefont {J.}~\bibnamefont {Motruk}}, \bibinfo {author} {\bibfnamefont {M.~P.}\ \bibnamefont {Zaletel}},\ and\ \bibinfo {author} {\bibfnamefont {J.~E.}\ \bibnamefont {Moore}},\ }\bibfield  {title} {\bibinfo {title} {Chiral spin liquid phase of the triangular lattice {Hubbard} model: A density matrix renormalization group study},\ }\href {https://doi.org/10.1103/PhysRevX.10.021042} {\bibfield  {journal} {\bibinfo  {journal} {Physical Review X}\ }\textbf {\bibinfo {volume} {10}},\ \bibinfo {pages} {021042} (\bibinfo {year} {2020})}\BibitemShut {NoStop}%
\bibitem [{\citenamefont {Chandran}\ \emph {et~al.}(2011)\citenamefont {Chandran}, \citenamefont {Hermanns}, \citenamefont {Regnault},\ and\ \citenamefont {Bernevig}}]{chandran2011bulkedge}%
  \BibitemOpen
  \bibfield  {author} {\bibinfo {author} {\bibfnamefont {A.}~\bibnamefont {Chandran}}, \bibinfo {author} {\bibfnamefont {M.}~\bibnamefont {Hermanns}}, \bibinfo {author} {\bibfnamefont {N.}~\bibnamefont {Regnault}},\ and\ \bibinfo {author} {\bibfnamefont {B.~A.}\ \bibnamefont {Bernevig}},\ }\bibfield  {title} {\bibinfo {title} {Bulk-edge correspondence in entanglement spectra},\ }\href {https://doi.org/10.1103/PhysRevB.84.205136} {\bibfield  {journal} {\bibinfo  {journal} {Physical Review B}\ }\textbf {\bibinfo {volume} {84}},\ \bibinfo {pages} {205136} (\bibinfo {year} {2011})}\BibitemShut {NoStop}%
\bibitem [{\citenamefont {Qi}\ \emph {et~al.}(2012)\citenamefont {Qi}, \citenamefont {Katsura},\ and\ \citenamefont {Ludwig}}]{qi2012general}%
  \BibitemOpen
  \bibfield  {author} {\bibinfo {author} {\bibfnamefont {X.-L.}\ \bibnamefont {Qi}}, \bibinfo {author} {\bibfnamefont {H.}~\bibnamefont {Katsura}},\ and\ \bibinfo {author} {\bibfnamefont {A.~W.~W.}\ \bibnamefont {Ludwig}},\ }\bibfield  {title} {\bibinfo {title} {General relationship between the entanglement spectrum and the edge state spectrum of topological quantum states},\ }\href {https://doi.org/10.1103/PhysRevLett.108.196402} {\bibfield  {journal} {\bibinfo  {journal} {Physical Review Letters}\ }\textbf {\bibinfo {volume} {108}},\ \bibinfo {pages} {196402} (\bibinfo {year} {2012})}\BibitemShut {NoStop}%
\bibitem [{\citenamefont {Dubail}\ \emph {et~al.}(2012)\citenamefont {Dubail}, \citenamefont {Read},\ and\ \citenamefont {Rezayi}}]{dubail2012edge}%
  \BibitemOpen
  \bibfield  {author} {\bibinfo {author} {\bibfnamefont {J.}~\bibnamefont {Dubail}}, \bibinfo {author} {\bibfnamefont {N.}~\bibnamefont {Read}},\ and\ \bibinfo {author} {\bibfnamefont {E.~H.}\ \bibnamefont {Rezayi}},\ }\bibfield  {title} {\bibinfo {title} {Edge-state inner products and real-space entanglement spectrum of trial quantum {Hall} states},\ }\href {https://doi.org/10.1103/PhysRevB.86.245310} {\bibfield  {journal} {\bibinfo  {journal} {Physical Review B}\ }\textbf {\bibinfo {volume} {86}},\ \bibinfo {pages} {245310} (\bibinfo {year} {2012})}\BibitemShut {NoStop}%
\bibitem [{\citenamefont {Grushin}\ \emph {et~al.}(2015)\citenamefont {Grushin}, \citenamefont {Motruk}, \citenamefont {Zaletel},\ and\ \citenamefont {Pollmann}}]{Grushin2015}%
  \BibitemOpen
  \bibfield  {author} {\bibinfo {author} {\bibfnamefont {A.~G.}\ \bibnamefont {Grushin}}, \bibinfo {author} {\bibfnamefont {J.}~\bibnamefont {Motruk}}, \bibinfo {author} {\bibfnamefont {M.~P.}\ \bibnamefont {Zaletel}},\ and\ \bibinfo {author} {\bibfnamefont {F.}~\bibnamefont {Pollmann}},\ }\bibfield  {title} {\bibinfo {title} {Characterization and stability of a fermionic {$\nu=1/3$} fractional chern insulator},\ }\href {https://doi.org/10.1103/PhysRevB.91.035136} {\bibfield  {journal} {\bibinfo  {journal} {Physical Review B}\ }\textbf {\bibinfo {volume} {91}},\ \bibinfo {pages} {035136} (\bibinfo {year} {2015})},\ \Eprint {https://arxiv.org/abs/1407.6985} {arXiv:1407.6985 [cond-mat.str-el]} \BibitemShut {NoStop}%
\bibitem [{\citenamefont {Fidkowski}(2010)}]{fidkowski2010entanglement}%
  \BibitemOpen
  \bibfield  {author} {\bibinfo {author} {\bibfnamefont {L.}~\bibnamefont {Fidkowski}},\ }\bibfield  {title} {\bibinfo {title} {Entanglement spectrum of topological insulators and superconductors},\ }\href {https://doi.org/10.1103/PhysRevLett.104.130502} {\bibfield  {journal} {\bibinfo  {journal} {Phys. Rev. Lett.}\ }\textbf {\bibinfo {volume} {104}},\ \bibinfo {pages} {130502} (\bibinfo {year} {2010})}\BibitemShut {NoStop}%
\bibitem [{\citenamefont {Wen}(1990)}]{wen1990chiral}%
  \BibitemOpen
  \bibfield  {author} {\bibinfo {author} {\bibfnamefont {X.~G.}\ \bibnamefont {Wen}},\ }\bibfield  {title} {\bibinfo {title} {Chiral luttinger liquid and the edge excitations in the fractional quantum hall states},\ }\href {https://doi.org/10.1103/PhysRevB.41.12838} {\bibfield  {journal} {\bibinfo  {journal} {Phys. Rev. B}\ }\textbf {\bibinfo {volume} {41}},\ \bibinfo {pages} {12838} (\bibinfo {year} {1990})}\BibitemShut {NoStop}%
\bibitem [{\citenamefont {Liao}\ \emph {et~al.}(2019)\citenamefont {Liao}, \citenamefont {Liu}, \citenamefont {Wang},\ and\ \citenamefont {Xiang}}]{liao2019differentiable}%
  \BibitemOpen
  \bibfield  {author} {\bibinfo {author} {\bibfnamefont {H.-J.}\ \bibnamefont {Liao}}, \bibinfo {author} {\bibfnamefont {J.-G.}\ \bibnamefont {Liu}}, \bibinfo {author} {\bibfnamefont {L.}~\bibnamefont {Wang}},\ and\ \bibinfo {author} {\bibfnamefont {T.}~\bibnamefont {Xiang}},\ }\bibfield  {title} {\bibinfo {title} {Differentiable programming tensor networks},\ }\href {https://doi.org/10.1103/PhysRevX.9.031041} {\bibfield  {journal} {\bibinfo  {journal} {Physical Review X}\ }\textbf {\bibinfo {volume} {9}},\ \bibinfo {pages} {031041} (\bibinfo {year} {2019})}\BibitemShut {NoStop}%
\bibitem [{\citenamefont {Mo{\v{c}}kus}(1975)}]{mockus1975bayesian}%
  \BibitemOpen
  \bibfield  {author} {\bibinfo {author} {\bibfnamefont {J.}~\bibnamefont {Mo{\v{c}}kus}},\ }\bibfield  {title} {\bibinfo {title} {On {Bayesian} methods for seeking the extremum},\ }in\ \href {https://doi.org/10.1007/3-540-07165-2_55} {\emph {\bibinfo {booktitle} {Optimization Techniques IFIP Technical Conference}}},\ \bibinfo {series} {Lecture Notes in Computer Science}, Vol.~\bibinfo {volume} {27},\ \bibinfo {editor} {edited by\ \bibinfo {editor} {\bibfnamefont {G.~I.}\ \bibnamefont {Marchuk}}}\ (\bibinfo  {publisher} {Springer},\ \bibinfo {year} {1975})\ pp.\ \bibinfo {pages} {400--404}\BibitemShut {NoStop}%
\bibitem [{\citenamefont {Jones}\ \emph {et~al.}(1998)\citenamefont {Jones}, \citenamefont {Schonlau},\ and\ \citenamefont {Welch}}]{jones1998efficient}%
  \BibitemOpen
  \bibfield  {author} {\bibinfo {author} {\bibfnamefont {D.~R.}\ \bibnamefont {Jones}}, \bibinfo {author} {\bibfnamefont {M.}~\bibnamefont {Schonlau}},\ and\ \bibinfo {author} {\bibfnamefont {W.~J.}\ \bibnamefont {Welch}},\ }\bibfield  {title} {\bibinfo {title} {Efficient global optimization of expensive black-box functions},\ }\href {https://doi.org/10.1023/A:1008306431147} {\bibfield  {journal} {\bibinfo  {journal} {Journal of Global Optimization}\ }\textbf {\bibinfo {volume} {13}},\ \bibinfo {pages} {455} (\bibinfo {year} {1998})}\BibitemShut {NoStop}%
\bibitem [{\citenamefont {Thouless}\ \emph {et~al.}(1982)\citenamefont {Thouless}, \citenamefont {Kohmoto}, \citenamefont {Nightingale},\ and\ \citenamefont {den Nijs}}]{thouless1982quantized}%
  \BibitemOpen
  \bibfield  {author} {\bibinfo {author} {\bibfnamefont {D.~J.}\ \bibnamefont {Thouless}}, \bibinfo {author} {\bibfnamefont {M.}~\bibnamefont {Kohmoto}}, \bibinfo {author} {\bibfnamefont {M.~P.}\ \bibnamefont {Nightingale}},\ and\ \bibinfo {author} {\bibfnamefont {M.}~\bibnamefont {den Nijs}},\ }\bibfield  {title} {\bibinfo {title} {Quantized {Hall} conductance in a two-dimensional periodic potential},\ }\href {https://doi.org/10.1103/PhysRevLett.49.405} {\bibfield  {journal} {\bibinfo  {journal} {Phys. Rev. Lett.}\ }\textbf {\bibinfo {volume} {49}},\ \bibinfo {pages} {405} (\bibinfo {year} {1982})}\BibitemShut {NoStop}%
\bibitem [{\citenamefont {Hatsugai}(1993)}]{hatsugai1993chern}%
  \BibitemOpen
  \bibfield  {author} {\bibinfo {author} {\bibfnamefont {Y.}~\bibnamefont {Hatsugai}},\ }\bibfield  {title} {\bibinfo {title} {Chern number and edge states in the integer quantum hall effect},\ }\href {https://doi.org/10.1103/PhysRevLett.71.3697} {\bibfield  {journal} {\bibinfo  {journal} {Phys. Rev. Lett.}\ }\textbf {\bibinfo {volume} {71}},\ \bibinfo {pages} {3697} (\bibinfo {year} {1993})}\BibitemShut {NoStop}%
\bibitem [{\citenamefont {Laughlin}(1981)}]{laughlin1981quantized}%
  \BibitemOpen
  \bibfield  {author} {\bibinfo {author} {\bibfnamefont {R.~B.}\ \bibnamefont {Laughlin}},\ }\bibfield  {title} {\bibinfo {title} {Quantized hall conductivity in two dimensions},\ }\href {https://doi.org/10.1103/PhysRevB.23.5632} {\bibfield  {journal} {\bibinfo  {journal} {Phys. Rev. B}\ }\textbf {\bibinfo {volume} {23}},\ \bibinfo {pages} {5632} (\bibinfo {year} {1981})}\BibitemShut {NoStop}%
\bibitem [{\citenamefont {Zaletel}\ \emph {et~al.}(2014)\citenamefont {Zaletel}, \citenamefont {Mong},\ and\ \citenamefont {Pollmann}}]{zaletel2014flux}%
  \BibitemOpen
  \bibfield  {author} {\bibinfo {author} {\bibfnamefont {M.~P.}\ \bibnamefont {Zaletel}}, \bibinfo {author} {\bibfnamefont {R.~S.~K.}\ \bibnamefont {Mong}},\ and\ \bibinfo {author} {\bibfnamefont {F.}~\bibnamefont {Pollmann}},\ }\bibfield  {title} {\bibinfo {title} {Flux insertion, entanglement, and quantized responses},\ }\href {https://doi.org/10.1088/1742-5468/2014/10/P10007} {\bibfield  {journal} {\bibinfo  {journal} {J. Stat. Mech.}\ }\textbf {\bibinfo {volume} {2014}},\ \bibinfo {pages} {P10007} (\bibinfo {year} {2014})},\ \Eprint {https://arxiv.org/abs/1405.6028} {arXiv:1405.6028} \BibitemShut {NoStop}%
\bibitem [{\citenamefont {Haldane}(1988)}]{Haldane1988}%
  \BibitemOpen
  \bibfield  {author} {\bibinfo {author} {\bibfnamefont {F.~D.~M.}\ \bibnamefont {Haldane}},\ }\bibfield  {title} {\bibinfo {title} {Model for a quantum hall effect without landau levels: Condensed-matter realization of the ``parity anomaly''},\ }\href {https://doi.org/10.1103/PhysRevLett.61.2015} {\bibfield  {journal} {\bibinfo  {journal} {Physical Review Letters}\ }\textbf {\bibinfo {volume} {61}},\ \bibinfo {pages} {2015} (\bibinfo {year} {1988})}\BibitemShut {NoStop}%
\bibitem [{\citenamefont {Cai}\ \emph {et~al.}(2023)\citenamefont {Cai} \emph {et~al.}}]{cai2023signatures}%
  \BibitemOpen
  \bibfield  {author} {\bibinfo {author} {\bibfnamefont {J.}~\bibnamefont {Cai}} \emph {et~al.},\ }\bibfield  {title} {\bibinfo {title} {Signatures of fractional quantum anomalous {Hall} states in twisted {MoTe$_2$}},\ }\href {https://doi.org/10.1038/s41586-023-06289-w} {\bibfield  {journal} {\bibinfo  {journal} {Nature}\ }\textbf {\bibinfo {volume} {622}},\ \bibinfo {pages} {63} (\bibinfo {year} {2023})}\BibitemShut {NoStop}%
\bibitem [{\citenamefont {Zeng}\ \emph {et~al.}(2023)\citenamefont {Zeng} \emph {et~al.}}]{zeng2023thermodynamic}%
  \BibitemOpen
  \bibfield  {author} {\bibinfo {author} {\bibfnamefont {Y.}~\bibnamefont {Zeng}} \emph {et~al.},\ }\bibfield  {title} {\bibinfo {title} {Thermodynamic evidence of fractional {Chern} insulator in moir'e {MoTe$_2$}},\ }\href {https://doi.org/10.1038/s41586-023-06452-3} {\bibfield  {journal} {\bibinfo  {journal} {Nature}\ }\textbf {\bibinfo {volume} {622}},\ \bibinfo {pages} {69} (\bibinfo {year} {2023})}\BibitemShut {NoStop}%
\bibitem [{\citenamefont {Park}\ \emph {et~al.}(2023)\citenamefont {Park} \emph {et~al.}}]{park2023observation}%
  \BibitemOpen
  \bibfield  {author} {\bibinfo {author} {\bibfnamefont {H.}~\bibnamefont {Park}} \emph {et~al.},\ }\bibfield  {title} {\bibinfo {title} {Observation of fractionally quantized anomalous {Hall} effect},\ }\href {https://doi.org/10.1038/s41586-023-06536-0} {\bibfield  {journal} {\bibinfo  {journal} {Nature}\ }\textbf {\bibinfo {volume} {622}},\ \bibinfo {pages} {74} (\bibinfo {year} {2023})}\BibitemShut {NoStop}%
\bibitem [{\citenamefont {Xu}\ \emph {et~al.}(2023)\citenamefont {Xu} \emph {et~al.}}]{xu2023observation}%
  \BibitemOpen
  \bibfield  {author} {\bibinfo {author} {\bibfnamefont {F.}~\bibnamefont {Xu}} \emph {et~al.},\ }\bibfield  {title} {\bibinfo {title} {Observation of integer and fractional quantum anomalous {Hall} effects in twisted bilayer {MoTe$_2$}},\ }\href {https://doi.org/10.1103/PhysRevX.13.031037} {\bibfield  {journal} {\bibinfo  {journal} {Phys. Rev. X}\ }\textbf {\bibinfo {volume} {13}},\ \bibinfo {pages} {031037} (\bibinfo {year} {2023})}\BibitemShut {NoStop}%
\bibitem [{\citenamefont {Lu}\ \emph {et~al.}(2024)\citenamefont {Lu} \emph {et~al.}}]{lu2024fractional}%
  \BibitemOpen
  \bibfield  {author} {\bibinfo {author} {\bibfnamefont {Z.}~\bibnamefont {Lu}} \emph {et~al.},\ }\bibfield  {title} {\bibinfo {title} {Fractional quantum anomalous {Hall} effect in multilayer graphene},\ }\href {https://doi.org/10.1038/s41586-023-07010-7} {\bibfield  {journal} {\bibinfo  {journal} {Nature}\ }\textbf {\bibinfo {volume} {626}},\ \bibinfo {pages} {759} (\bibinfo {year} {2024})}\BibitemShut {NoStop}%
\bibitem [{\citenamefont {Tang}\ \emph {et~al.}(2011)\citenamefont {Tang}, \citenamefont {Mei},\ and\ \citenamefont {Wen}}]{tang2011high}%
  \BibitemOpen
  \bibfield  {author} {\bibinfo {author} {\bibfnamefont {E.}~\bibnamefont {Tang}}, \bibinfo {author} {\bibfnamefont {J.-W.}\ \bibnamefont {Mei}},\ and\ \bibinfo {author} {\bibfnamefont {X.-G.}\ \bibnamefont {Wen}},\ }\bibfield  {title} {\bibinfo {title} {High-temperature fractional quantum {Hall} states},\ }\href {https://doi.org/10.1103/PhysRevLett.106.236802} {\bibfield  {journal} {\bibinfo  {journal} {Phys. Rev. Lett.}\ }\textbf {\bibinfo {volume} {106}},\ \bibinfo {pages} {236802} (\bibinfo {year} {2011})}\BibitemShut {NoStop}%
\bibitem [{\citenamefont {Sun}\ \emph {et~al.}(2011)\citenamefont {Sun}, \citenamefont {Gu}, \citenamefont {Katsura},\ and\ \citenamefont {Das~Sarma}}]{sun2011nearly}%
  \BibitemOpen
  \bibfield  {author} {\bibinfo {author} {\bibfnamefont {K.}~\bibnamefont {Sun}}, \bibinfo {author} {\bibfnamefont {Z.}~\bibnamefont {Gu}}, \bibinfo {author} {\bibfnamefont {H.}~\bibnamefont {Katsura}},\ and\ \bibinfo {author} {\bibfnamefont {S.}~\bibnamefont {Das~Sarma}},\ }\bibfield  {title} {\bibinfo {title} {Nearly flatbands with nontrivial topology},\ }\href {https://doi.org/10.1103/PhysRevLett.106.236803} {\bibfield  {journal} {\bibinfo  {journal} {Phys. Rev. Lett.}\ }\textbf {\bibinfo {volume} {106}},\ \bibinfo {pages} {236803} (\bibinfo {year} {2011})}\BibitemShut {NoStop}%
\bibitem [{\citenamefont {Neupert}\ \emph {et~al.}(2011)\citenamefont {Neupert}, \citenamefont {Santos}, \citenamefont {Chamon},\ and\ \citenamefont {Mudry}}]{neupert2011fractional}%
  \BibitemOpen
  \bibfield  {author} {\bibinfo {author} {\bibfnamefont {T.}~\bibnamefont {Neupert}}, \bibinfo {author} {\bibfnamefont {L.}~\bibnamefont {Santos}}, \bibinfo {author} {\bibfnamefont {C.}~\bibnamefont {Chamon}},\ and\ \bibinfo {author} {\bibfnamefont {C.}~\bibnamefont {Mudry}},\ }\bibfield  {title} {\bibinfo {title} {Fractional quantum {Hall} states at zero magnetic field},\ }\href {https://doi.org/10.1103/PhysRevLett.106.236804} {\bibfield  {journal} {\bibinfo  {journal} {Phys. Rev. Lett.}\ }\textbf {\bibinfo {volume} {106}},\ \bibinfo {pages} {236804} (\bibinfo {year} {2011})}\BibitemShut {NoStop}%
\bibitem [{\citenamefont {Sheng}\ \emph {et~al.}(2011)\citenamefont {Sheng}, \citenamefont {Gu}, \citenamefont {Sun},\ and\ \citenamefont {Sheng}}]{sheng2011fractional}%
  \BibitemOpen
  \bibfield  {author} {\bibinfo {author} {\bibfnamefont {D.~N.}\ \bibnamefont {Sheng}}, \bibinfo {author} {\bibfnamefont {Z.-C.}\ \bibnamefont {Gu}}, \bibinfo {author} {\bibfnamefont {K.}~\bibnamefont {Sun}},\ and\ \bibinfo {author} {\bibfnamefont {L.}~\bibnamefont {Sheng}},\ }\bibfield  {title} {\bibinfo {title} {Fractional quantum {Hall} effect in the absence of {Landau} levels},\ }\href {https://doi.org/10.1038/ncomms1380} {\bibfield  {journal} {\bibinfo  {journal} {Nat. Commun.}\ }\textbf {\bibinfo {volume} {2}},\ \bibinfo {pages} {389} (\bibinfo {year} {2011})}\BibitemShut {NoStop}%
\bibitem [{\citenamefont {Regnault}\ and\ \citenamefont {Bernevig}(2011)}]{regnault2011fractional}%
  \BibitemOpen
  \bibfield  {author} {\bibinfo {author} {\bibfnamefont {N.}~\bibnamefont {Regnault}}\ and\ \bibinfo {author} {\bibfnamefont {B.~A.}\ \bibnamefont {Bernevig}},\ }\bibfield  {title} {\bibinfo {title} {Fractional chern insulator},\ }\href {https://doi.org/10.1103/PhysRevX.1.021014} {\bibfield  {journal} {\bibinfo  {journal} {Physical Review X}\ }\textbf {\bibinfo {volume} {1}},\ \bibinfo {pages} {021014} (\bibinfo {year} {2011})}\BibitemShut {NoStop}%
\bibitem [{\citenamefont {Bergholtz}\ and\ \citenamefont {Liu}(2013)}]{bergholtz2013flat}%
  \BibitemOpen
  \bibfield  {author} {\bibinfo {author} {\bibfnamefont {E.~J.}\ \bibnamefont {Bergholtz}}\ and\ \bibinfo {author} {\bibfnamefont {Z.}~\bibnamefont {Liu}},\ }\href@noop {} {\bibinfo {title} {Topological flat band models and fractional {Chern} insulators}} (\bibinfo {year} {2013}),\ \Eprint {https://arxiv.org/abs/1308.0343} {arXiv:1308.0343} \BibitemShut {NoStop}%
\bibitem [{\citenamefont {Parameswaran}\ \emph {et~al.}(2013)\citenamefont {Parameswaran}, \citenamefont {Roy},\ and\ \citenamefont {Sondhi}}]{parameswaran2013fractional}%
  \BibitemOpen
  \bibfield  {author} {\bibinfo {author} {\bibfnamefont {S.~A.}\ \bibnamefont {Parameswaran}}, \bibinfo {author} {\bibfnamefont {R.}~\bibnamefont {Roy}},\ and\ \bibinfo {author} {\bibfnamefont {S.~L.}\ \bibnamefont {Sondhi}},\ }\bibfield  {title} {\bibinfo {title} {Fractional quantum {Hall} physics in topological flat bands},\ }\href {https://doi.org/10.1016/j.crhy.2013.04.003} {\bibfield  {journal} {\bibinfo  {journal} {C. R. Phys.}\ }\textbf {\bibinfo {volume} {14}},\ \bibinfo {pages} {816} (\bibinfo {year} {2013})}\BibitemShut {NoStop}%
\bibitem [{\citenamefont {Liu}\ and\ \citenamefont {Bergholtz}(2023)}]{liu2023recent}%
  \BibitemOpen
  \bibfield  {author} {\bibinfo {author} {\bibfnamefont {Z.}~\bibnamefont {Liu}}\ and\ \bibinfo {author} {\bibfnamefont {E.~J.}\ \bibnamefont {Bergholtz}},\ }\href@noop {} {\bibinfo {title} {Recent developments in fractional {Chern} insulators}} (\bibinfo {year} {2023}),\ \Eprint {https://arxiv.org/abs/2208.08449} {arXiv:2208.08449} \BibitemShut {NoStop}%
\bibitem [{\citenamefont {Roy}(2014)}]{roy2014geometry}%
  \BibitemOpen
  \bibfield  {author} {\bibinfo {author} {\bibfnamefont {R.}~\bibnamefont {Roy}},\ }\bibfield  {title} {\bibinfo {title} {Band geometry of fractional topological insulators},\ }\href {https://doi.org/10.1103/PhysRevB.90.165139} {\bibfield  {journal} {\bibinfo  {journal} {Phys. Rev. B}\ }\textbf {\bibinfo {volume} {90}},\ \bibinfo {pages} {165139} (\bibinfo {year} {2014})}\BibitemShut {NoStop}%
\bibitem [{\citenamefont {Jackson}\ \emph {et~al.}(2015)\citenamefont {Jackson}, \citenamefont {M{\"o}ller},\ and\ \citenamefont {Roy}}]{jackson2015geometric}%
  \BibitemOpen
  \bibfield  {author} {\bibinfo {author} {\bibfnamefont {T.~S.}\ \bibnamefont {Jackson}}, \bibinfo {author} {\bibfnamefont {G.}~\bibnamefont {M{\"o}ller}},\ and\ \bibinfo {author} {\bibfnamefont {R.}~\bibnamefont {Roy}},\ }\bibfield  {title} {\bibinfo {title} {Geometric stability of topological lattice phases},\ }\href {https://doi.org/10.1038/ncomms9629} {\bibfield  {journal} {\bibinfo  {journal} {Nat. Commun.}\ }\textbf {\bibinfo {volume} {6}},\ \bibinfo {pages} {8629} (\bibinfo {year} {2015})}\BibitemShut {NoStop}%
\bibitem [{\citenamefont {Lee}\ \emph {et~al.}(2017)\citenamefont {Lee}, \citenamefont {Claassen},\ and\ \citenamefont {Thomale}}]{lee2017engineering}%
  \BibitemOpen
  \bibfield  {author} {\bibinfo {author} {\bibfnamefont {C.~H.}\ \bibnamefont {Lee}}, \bibinfo {author} {\bibfnamefont {M.}~\bibnamefont {Claassen}},\ and\ \bibinfo {author} {\bibfnamefont {R.}~\bibnamefont {Thomale}},\ }\bibfield  {title} {\bibinfo {title} {Band structure engineering of ideal fractional {Chern} insulators},\ }\href {https://doi.org/10.1103/PhysRevB.96.165150} {\bibfield  {journal} {\bibinfo  {journal} {Phys. Rev. B}\ }\textbf {\bibinfo {volume} {96}},\ \bibinfo {pages} {165150} (\bibinfo {year} {2017})}\BibitemShut {NoStop}%
\bibitem [{\citenamefont {Ledwith}\ \emph {et~al.}(2020)\citenamefont {Ledwith}, \citenamefont {Tarnopolsky}, \citenamefont {Khalaf},\ and\ \citenamefont {Vishwanath}}]{ledwith2020fractional}%
  \BibitemOpen
  \bibfield  {author} {\bibinfo {author} {\bibfnamefont {P.~J.}\ \bibnamefont {Ledwith}}, \bibinfo {author} {\bibfnamefont {G.}~\bibnamefont {Tarnopolsky}}, \bibinfo {author} {\bibfnamefont {E.}~\bibnamefont {Khalaf}},\ and\ \bibinfo {author} {\bibfnamefont {A.}~\bibnamefont {Vishwanath}},\ }\bibfield  {title} {\bibinfo {title} {Fractional {Chern} insulator states in twisted bilayer graphene: An analytical approach},\ }\href {https://doi.org/10.1103/PhysRevResearch.2.023237} {\bibfield  {journal} {\bibinfo  {journal} {Phys. Rev. Research}\ }\textbf {\bibinfo {volume} {2}},\ \bibinfo {pages} {023237} (\bibinfo {year} {2020})}\BibitemShut {NoStop}%
\bibitem [{\citenamefont {Ozawa}\ and\ \citenamefont {Mera}(2021)}]{ozawa2021relations}%
  \BibitemOpen
  \bibfield  {author} {\bibinfo {author} {\bibfnamefont {T.}~\bibnamefont {Ozawa}}\ and\ \bibinfo {author} {\bibfnamefont {B.}~\bibnamefont {Mera}},\ }\bibfield  {title} {\bibinfo {title} {Relations between topology and the quantum metric for {Chern} insulators},\ }\href {https://doi.org/10.1103/PhysRevB.104.045103} {\bibfield  {journal} {\bibinfo  {journal} {Phys. Rev. B}\ }\textbf {\bibinfo {volume} {104}},\ \bibinfo {pages} {045103} (\bibinfo {year} {2021})}\BibitemShut {NoStop}%
\bibitem [{\citenamefont {Mera}\ and\ \citenamefont {Ozawa}(2021)}]{mera2021kahler}%
  \BibitemOpen
  \bibfield  {author} {\bibinfo {author} {\bibfnamefont {B.}~\bibnamefont {Mera}}\ and\ \bibinfo {author} {\bibfnamefont {T.}~\bibnamefont {Ozawa}},\ }\bibfield  {title} {\bibinfo {title} {{K\"ahler} geometry and {Chern} insulators: Relations between topology and the quantum metric},\ }\href {https://doi.org/10.1103/PhysRevB.104.045104} {\bibfield  {journal} {\bibinfo  {journal} {Phys. Rev. B}\ }\textbf {\bibinfo {volume} {104}},\ \bibinfo {pages} {045104} (\bibinfo {year} {2021})}\BibitemShut {NoStop}%
\bibitem [{\citenamefont {Wang}\ \emph {et~al.}(2021)\citenamefont {Wang}, \citenamefont {Cano}, \citenamefont {Millis}, \citenamefont {Liu},\ and\ \citenamefont {Yang}}]{wang2021exact}%
  \BibitemOpen
  \bibfield  {author} {\bibinfo {author} {\bibfnamefont {J.}~\bibnamefont {Wang}}, \bibinfo {author} {\bibfnamefont {J.}~\bibnamefont {Cano}}, \bibinfo {author} {\bibfnamefont {A.~J.}\ \bibnamefont {Millis}}, \bibinfo {author} {\bibfnamefont {Z.}~\bibnamefont {Liu}},\ and\ \bibinfo {author} {\bibfnamefont {B.}~\bibnamefont {Yang}},\ }\bibfield  {title} {\bibinfo {title} {Exact {Landau} level description of geometry and interaction in a flatband},\ }\href {https://doi.org/10.1103/PhysRevLett.127.246403} {\bibfield  {journal} {\bibinfo  {journal} {Phys. Rev. Lett.}\ }\textbf {\bibinfo {volume} {127}},\ \bibinfo {pages} {246403} (\bibinfo {year} {2021})}\BibitemShut {NoStop}%
\bibitem [{\citenamefont {Varjas}\ \emph {et~al.}(2022)\citenamefont {Varjas}, \citenamefont {Abouelkomsan}, \citenamefont {Yang},\ and\ \citenamefont {Bergholtz}}]{varjas2022constant}%
  \BibitemOpen
  \bibfield  {author} {\bibinfo {author} {\bibfnamefont {D.}~\bibnamefont {Varjas}}, \bibinfo {author} {\bibfnamefont {A.}~\bibnamefont {Abouelkomsan}}, \bibinfo {author} {\bibfnamefont {K.}~\bibnamefont {Yang}},\ and\ \bibinfo {author} {\bibfnamefont {E.~J.}\ \bibnamefont {Bergholtz}},\ }\bibfield  {title} {\bibinfo {title} {Topological lattice models with constant {Berry} curvature},\ }\href {https://doi.org/10.21468/SciPostPhys.12.4.118} {\bibfield  {journal} {\bibinfo  {journal} {SciPost Phys.}\ }\textbf {\bibinfo {volume} {12}},\ \bibinfo {pages} {118} (\bibinfo {year} {2022})}\BibitemShut {NoStop}%
\bibitem [{\citenamefont {Ledwith}\ \emph {et~al.}(2023)\citenamefont {Ledwith}, \citenamefont {Vishwanath},\ and\ \citenamefont {Parker}}]{ledwith2023vortexability}%
  \BibitemOpen
  \bibfield  {author} {\bibinfo {author} {\bibfnamefont {P.~J.}\ \bibnamefont {Ledwith}}, \bibinfo {author} {\bibfnamefont {A.}~\bibnamefont {Vishwanath}},\ and\ \bibinfo {author} {\bibfnamefont {D.~E.}\ \bibnamefont {Parker}},\ }\bibfield  {title} {\bibinfo {title} {Vortexability: A unifying criterion for ideal fractional {Chern} insulators},\ }\href {https://doi.org/10.1103/PhysRevB.108.205144} {\bibfield  {journal} {\bibinfo  {journal} {Phys. Rev. B}\ }\textbf {\bibinfo {volume} {108}},\ \bibinfo {pages} {205144} (\bibinfo {year} {2023})}\BibitemShut {NoStop}%
\bibitem [{\citenamefont {Estienne}\ \emph {et~al.}(2023)\citenamefont {Estienne}, \citenamefont {Regnault},\ and\ \citenamefont {Cr{\'e}pel}}]{estienne2023curved}%
  \BibitemOpen
  \bibfield  {author} {\bibinfo {author} {\bibfnamefont {B.}~\bibnamefont {Estienne}}, \bibinfo {author} {\bibfnamefont {N.}~\bibnamefont {Regnault}},\ and\ \bibinfo {author} {\bibfnamefont {V.}~\bibnamefont {Cr{\'e}pel}},\ }\bibfield  {title} {\bibinfo {title} {Ideal {Chern} bands as {Landau} levels in curved space},\ }\href {https://doi.org/10.1103/PhysRevResearch.5.L032048} {\bibfield  {journal} {\bibinfo  {journal} {Phys. Rev. Research}\ }\textbf {\bibinfo {volume} {5}},\ \bibinfo {pages} {L032048} (\bibinfo {year} {2023})}\BibitemShut {NoStop}%
\bibitem [{\citenamefont {Okuma}(2024)}]{okuma2024vortex}%
  \BibitemOpen
  \bibfield  {author} {\bibinfo {author} {\bibfnamefont {N.}~\bibnamefont {Okuma}},\ }\bibfield  {title} {\bibinfo {title} {Constructing vortex functions and basis states of {Chern} insulators: Ideal condition, inequality from index theorem, and coherentlike states on the von {Neumann} lattice},\ }\href {https://doi.org/10.1103/PhysRevB.110.245112} {\bibfield  {journal} {\bibinfo  {journal} {Phys. Rev. B}\ }\textbf {\bibinfo {volume} {110}},\ \bibinfo {pages} {245112} (\bibinfo {year} {2024})}\BibitemShut {NoStop}%
\bibitem [{\citenamefont {Fujimoto}\ \emph {et~al.}(2025)\citenamefont {Fujimoto}, \citenamefont {Parker}, \citenamefont {Dong}, \citenamefont {Khalaf}, \citenamefont {Vishwanath},\ and\ \citenamefont {Ledwith}}]{fujimoto2025higher}%
  \BibitemOpen
  \bibfield  {author} {\bibinfo {author} {\bibfnamefont {M.}~\bibnamefont {Fujimoto}}, \bibinfo {author} {\bibfnamefont {D.~E.}\ \bibnamefont {Parker}}, \bibinfo {author} {\bibfnamefont {J.}~\bibnamefont {Dong}}, \bibinfo {author} {\bibfnamefont {E.}~\bibnamefont {Khalaf}}, \bibinfo {author} {\bibfnamefont {A.}~\bibnamefont {Vishwanath}},\ and\ \bibinfo {author} {\bibfnamefont {P.~J.}\ \bibnamefont {Ledwith}},\ }\bibfield  {title} {\bibinfo {title} {Higher vortexability: Zero-field realization of higher {Landau} levels},\ }\href {https://doi.org/10.1103/PhysRevLett.134.106502} {\bibfield  {journal} {\bibinfo  {journal} {Phys. Rev. Lett.}\ }\textbf {\bibinfo {volume} {134}},\ \bibinfo {pages} {106502} (\bibinfo {year} {2025})}\BibitemShut {NoStop}%
\bibitem [{\citenamefont {Simon}\ \emph {et~al.}(2015)\citenamefont {Simon}, \citenamefont {Harper},\ and\ \citenamefont {Read}}]{simon2015zero}%
  \BibitemOpen
  \bibfield  {author} {\bibinfo {author} {\bibfnamefont {S.~H.}\ \bibnamefont {Simon}}, \bibinfo {author} {\bibfnamefont {F.}~\bibnamefont {Harper}},\ and\ \bibinfo {author} {\bibfnamefont {N.}~\bibnamefont {Read}},\ }\bibfield  {title} {\bibinfo {title} {Fractional {Chern} insulators in bands with zero {Berry} curvature},\ }\href {https://doi.org/10.1103/PhysRevB.92.195104} {\bibfield  {journal} {\bibinfo  {journal} {Phys. Rev. B}\ }\textbf {\bibinfo {volume} {92}},\ \bibinfo {pages} {195104} (\bibinfo {year} {2015})}\BibitemShut {NoStop}%
\bibitem [{\citenamefont {Lin}\ \emph {et~al.}(2025)\citenamefont {Lin}, \citenamefont {Lu}, \citenamefont {Yang}, \citenamefont {Zhai},\ and\ \citenamefont {Yao}}]{lin2025isolated}%
  \BibitemOpen
  \bibfield  {author} {\bibinfo {author} {\bibfnamefont {Z.}~\bibnamefont {Lin}}, \bibinfo {author} {\bibfnamefont {H.}~\bibnamefont {Lu}}, \bibinfo {author} {\bibfnamefont {W.}~\bibnamefont {Yang}}, \bibinfo {author} {\bibfnamefont {D.}~\bibnamefont {Zhai}},\ and\ \bibinfo {author} {\bibfnamefont {W.}~\bibnamefont {Yao}},\ }\bibfield  {title} {\bibinfo {title} {Fractional {Chern} insulator states in an isolated flat band of zero {Chern} number},\ }\href {https://doi.org/10.1016/j.newton.2025.100339} {\bibfield  {journal} {\bibinfo  {journal} {Newton}\ ,\ \bibinfo {pages} {100339}} (\bibinfo {year} {2025})}\BibitemShut {NoStop}%
\bibitem [{\citenamefont {Liu}\ \emph {et~al.}(2026{\natexlab{a}})\citenamefont {Liu}, \citenamefont {Perea-Causin}, \citenamefont {Liu},\ and\ \citenamefont {Bergholtz}}]{liu2026topological}%
  \BibitemOpen
  \bibfield  {author} {\bibinfo {author} {\bibfnamefont {H.}~\bibnamefont {Liu}}, \bibinfo {author} {\bibfnamefont {R.}~\bibnamefont {Perea-Causin}}, \bibinfo {author} {\bibfnamefont {Z.}~\bibnamefont {Liu}},\ and\ \bibinfo {author} {\bibfnamefont {E.~J.}\ \bibnamefont {Bergholtz}},\ }\bibfield  {title} {\bibinfo {title} {Topological order without band topology in moir{\'e} graphene},\ }\bibfield  {journal} {\bibinfo  {journal} {Phys. Rev. Research}\ }\href {https://doi.org/10.1103/jx5w-35z9} {10.1103/jx5w-35z9} (\bibinfo {year} {2026}{\natexlab{a}})\BibitemShut {NoStop}%
\bibitem [{\citenamefont {Liu}\ and\ \citenamefont {Po}(2026)}]{liu2026finite}%
  \BibitemOpen
  \bibfield  {author} {\bibinfo {author} {\bibfnamefont {T.}~\bibnamefont {Liu}}\ and\ \bibinfo {author} {\bibfnamefont {H.~C.}\ \bibnamefont {Po}},\ }\href@noop {} {\bibinfo {title} {Fractional {Chern} insulator in a finite-range one-band model}} (\bibinfo {year} {2026}),\ \Eprint {https://arxiv.org/abs/2611.34255} {arXiv:2611.34255 [cond-mat.str-el]} \BibitemShut {NoStop}%
\bibitem [{\citenamefont {Zhou}\ and\ \citenamefont {Zhang}(2026)}]{zhou2026mixedvalence}%
  \BibitemOpen
  \bibfield  {author} {\bibinfo {author} {\bibfnamefont {B.}~\bibnamefont {Zhou}}\ and\ \bibinfo {author} {\bibfnamefont {Y.-H.}\ \bibnamefont {Zhang}},\ }\href@noop {} {\bibinfo {title} {Mixed-valence fractional {Chern} insulators and fractionalized {Fermi} liquid in a topologically trivial band}} (\bibinfo {year} {2026}),\ \Eprint {https://arxiv.org/abs/2611.37958} {arXiv:2611.37958 [cond-mat.str-el]} \BibitemShut {NoStop}%
\bibitem [{\citenamefont {Zhang}\ \emph {et~al.}(2026)\citenamefont {Zhang}, \citenamefont {Xu}, \citenamefont {Li}, \citenamefont {Sarkar}, \citenamefont {Sun},\ and\ \citenamefont {Viswanathan}}]{zhang2026agentic}%
  \BibitemOpen
  \bibfield  {author} {\bibinfo {author} {\bibfnamefont {Y.}~\bibnamefont {Zhang}}, \bibinfo {author} {\bibfnamefont {C.}~\bibnamefont {Xu}}, \bibinfo {author} {\bibfnamefont {A.~B.}\ \bibnamefont {Li}}, \bibinfo {author} {\bibfnamefont {S.}~\bibnamefont {Sarkar}}, \bibinfo {author} {\bibfnamefont {K.}~\bibnamefont {Sun}},\ and\ \bibinfo {author} {\bibfnamefont {V.}~\bibnamefont {Viswanathan}},\ }\href@noop {} {\bibinfo {title} {Agentic swarms discover enhanchment of fractional {Chern} insulator gaps beyond ideal quantum geometry}} (\bibinfo {year} {2026}),\ \Eprint {https://arxiv.org/abs/2610.35934} {arXiv:2610.35934 [cond-mat.str-el]} \BibitemShut {NoStop}%
\bibitem [{\citenamefont {Laughlin}(1983)}]{laughlin1983anomalous}%
  \BibitemOpen
  \bibfield  {author} {\bibinfo {author} {\bibfnamefont {R.~B.}\ \bibnamefont {Laughlin}},\ }\bibfield  {title} {\bibinfo {title} {Anomalous quantum {Hall} effect: An incompressible quantum fluid with fractionally charged excitations},\ }\href {https://doi.org/10.1103/PhysRevLett.50.1395} {\bibfield  {journal} {\bibinfo  {journal} {Phys. Rev. Lett.}\ }\textbf {\bibinfo {volume} {50}},\ \bibinfo {pages} {1395} (\bibinfo {year} {1983})}\BibitemShut {NoStop}%
\bibitem [{\citenamefont {Liu}\ and\ \citenamefont {Bergholtz}(2013)}]{liu2013adiabatic}%
  \BibitemOpen
  \bibfield  {author} {\bibinfo {author} {\bibfnamefont {Z.}~\bibnamefont {Liu}}\ and\ \bibinfo {author} {\bibfnamefont {E.~J.}\ \bibnamefont {Bergholtz}},\ }\bibfield  {title} {\bibinfo {title} {From fractional {Chern} insulators to {Abelian} and non-{Abelian} fractional quantum {Hall} states: Adiabatic continuity and orbital entanglement spectrum},\ }\href {https://doi.org/10.1103/PhysRevB.87.035306} {\bibfield  {journal} {\bibinfo  {journal} {Phys. Rev. B}\ }\textbf {\bibinfo {volume} {87}},\ \bibinfo {pages} {035306} (\bibinfo {year} {2013})}\BibitemShut {NoStop}%
\bibitem [{\citenamefont {Niu}\ \emph {et~al.}(1985)\citenamefont {Niu}, \citenamefont {Thouless},\ and\ \citenamefont {Wu}}]{niu1985quantized}%
  \BibitemOpen
  \bibfield  {author} {\bibinfo {author} {\bibfnamefont {Q.}~\bibnamefont {Niu}}, \bibinfo {author} {\bibfnamefont {D.~J.}\ \bibnamefont {Thouless}},\ and\ \bibinfo {author} {\bibfnamefont {Y.-S.}\ \bibnamefont {Wu}},\ }\bibfield  {title} {\bibinfo {title} {Quantized {Hall} conductance as a topological invariant},\ }\href {https://doi.org/10.1103/PhysRevB.31.3372} {\bibfield  {journal} {\bibinfo  {journal} {Phys. Rev. B}\ }\textbf {\bibinfo {volume} {31}},\ \bibinfo {pages} {3372} (\bibinfo {year} {1985})}\BibitemShut {NoStop}%
\bibitem [{\citenamefont {Bergholtz}\ and\ \citenamefont {Karlhede}(2008)}]{bergholtz2008tao}%
  \BibitemOpen
  \bibfield  {author} {\bibinfo {author} {\bibfnamefont {E.~J.}\ \bibnamefont {Bergholtz}}\ and\ \bibinfo {author} {\bibfnamefont {A.}~\bibnamefont {Karlhede}},\ }\bibfield  {title} {\bibinfo {title} {Quantum {Hall} system in {Tao--Thouless} limit},\ }\href {https://doi.org/10.1103/PhysRevB.77.155308} {\bibfield  {journal} {\bibinfo  {journal} {Phys. Rev. B}\ }\textbf {\bibinfo {volume} {77}},\ \bibinfo {pages} {155308} (\bibinfo {year} {2008})}\BibitemShut {NoStop}%
\bibitem [{\citenamefont {Mong}\ \emph {et~al.}(2017)\citenamefont {Mong}, \citenamefont {Zaletel}, \citenamefont {Pollmann},\ and\ \citenamefont {Papi{\'c}}}]{mong2017fibonacci}%
  \BibitemOpen
  \bibfield  {author} {\bibinfo {author} {\bibfnamefont {R.~S.~K.}\ \bibnamefont {Mong}}, \bibinfo {author} {\bibfnamefont {M.~P.}\ \bibnamefont {Zaletel}}, \bibinfo {author} {\bibfnamefont {F.}~\bibnamefont {Pollmann}},\ and\ \bibinfo {author} {\bibfnamefont {Z.}~\bibnamefont {Papi{\'c}}},\ }\bibfield  {title} {\bibinfo {title} {Fibonacci anyons and charge density order in the 12/5 and 13/5 quantum {Hall} plateaus},\ }\href {https://doi.org/10.1103/PhysRevB.95.115136} {\bibfield  {journal} {\bibinfo  {journal} {Phys. Rev. B}\ }\textbf {\bibinfo {volume} {95}},\ \bibinfo {pages} {115136} (\bibinfo {year} {2017})}\BibitemShut {NoStop}%
\bibitem [{\citenamefont {Halperin}\ \emph {et~al.}(1986)\citenamefont {Halperin}, \citenamefont {Te{\v{s}}anovi{\'c}},\ and\ \citenamefont {Axel}}]{halperin1986compatibility}%
  \BibitemOpen
  \bibfield  {author} {\bibinfo {author} {\bibfnamefont {B.~I.}\ \bibnamefont {Halperin}}, \bibinfo {author} {\bibfnamefont {Z.}~\bibnamefont {Te{\v{s}}anovi{\'c}}},\ and\ \bibinfo {author} {\bibfnamefont {F.}~\bibnamefont {Axel}},\ }\bibfield  {title} {\bibinfo {title} {Compatibility of crystalline order and the quantized {Hall} effect},\ }\href {https://doi.org/10.1103/PhysRevLett.57.922} {\bibfield  {journal} {\bibinfo  {journal} {Phys. Rev. Lett.}\ }\textbf {\bibinfo {volume} {57}},\ \bibinfo {pages} {922} (\bibinfo {year} {1986})}\BibitemShut {NoStop}%
\bibitem [{\citenamefont {Te{\v{s}}anovi{\'c}}\ \emph {et~al.}(1989)\citenamefont {Te{\v{s}}anovi{\'c}}, \citenamefont {Axel},\ and\ \citenamefont {Halperin}}]{tesanovic1989hall}%
  \BibitemOpen
  \bibfield  {author} {\bibinfo {author} {\bibfnamefont {Z.}~\bibnamefont {Te{\v{s}}anovi{\'c}}}, \bibinfo {author} {\bibfnamefont {F.}~\bibnamefont {Axel}},\ and\ \bibinfo {author} {\bibfnamefont {B.~I.}\ \bibnamefont {Halperin}},\ }\bibfield  {title} {\bibinfo {title} {``{Hall} crystal'' versus {Wigner} crystal},\ }\href {https://doi.org/10.1103/PhysRevB.39.8525} {\bibfield  {journal} {\bibinfo  {journal} {Phys. Rev. B}\ }\textbf {\bibinfo {volume} {39}},\ \bibinfo {pages} {8525} (\bibinfo {year} {1989})}\BibitemShut {NoStop}%
\bibitem [{\citenamefont {Dong}\ \emph {et~al.}(2024)\citenamefont {Dong}, \citenamefont {Wang}, \citenamefont {Wang}, \citenamefont {Soejima}, \citenamefont {Zaletel}, \citenamefont {Vishwanath},\ and\ \citenamefont {Parker}}]{dong2024anomalous}%
  \BibitemOpen
  \bibfield  {author} {\bibinfo {author} {\bibfnamefont {J.}~\bibnamefont {Dong}}, \bibinfo {author} {\bibfnamefont {T.}~\bibnamefont {Wang}}, \bibinfo {author} {\bibfnamefont {T.}~\bibnamefont {Wang}}, \bibinfo {author} {\bibfnamefont {T.}~\bibnamefont {Soejima}}, \bibinfo {author} {\bibfnamefont {M.~P.}\ \bibnamefont {Zaletel}}, \bibinfo {author} {\bibfnamefont {A.}~\bibnamefont {Vishwanath}},\ and\ \bibinfo {author} {\bibfnamefont {D.~E.}\ \bibnamefont {Parker}},\ }\bibfield  {title} {\bibinfo {title} {Anomalous {Hall} crystals in rhombohedral multilayer graphene. {I}. interaction-driven {Chern} bands and fractional quantum {Hall} states at zero magnetic field},\ }\href {https://doi.org/10.1103/PhysRevLett.133.206503} {\bibfield  {journal} {\bibinfo  {journal} {Phys. Rev. Lett.}\ }\textbf {\bibinfo {volume} {133}},\ \bibinfo {pages} {206503} (\bibinfo {year} {2024})}\BibitemShut {NoStop}%
\bibitem [{\citenamefont {Soejima}\ \emph {et~al.}(2024)\citenamefont {Soejima}, \citenamefont {Dong}, \citenamefont {Wang}, \citenamefont {Wang}, \citenamefont {Zaletel}, \citenamefont {Vishwanath},\ and\ \citenamefont {Parker}}]{soejima2024anomalous}%
  \BibitemOpen
  \bibfield  {author} {\bibinfo {author} {\bibfnamefont {T.}~\bibnamefont {Soejima}}, \bibinfo {author} {\bibfnamefont {J.}~\bibnamefont {Dong}}, \bibinfo {author} {\bibfnamefont {T.}~\bibnamefont {Wang}}, \bibinfo {author} {\bibfnamefont {T.}~\bibnamefont {Wang}}, \bibinfo {author} {\bibfnamefont {M.~P.}\ \bibnamefont {Zaletel}}, \bibinfo {author} {\bibfnamefont {A.}~\bibnamefont {Vishwanath}},\ and\ \bibinfo {author} {\bibfnamefont {D.~E.}\ \bibnamefont {Parker}},\ }\bibfield  {title} {\bibinfo {title} {Anomalous {Hall} crystals in rhombohedral multilayer graphene. {II}. general mechanism and a minimal model},\ }\href {https://doi.org/10.1103/PhysRevB.110.205124} {\bibfield  {journal} {\bibinfo  {journal} {Phys. Rev. B}\ }\textbf {\bibinfo {volume} {110}},\ \bibinfo {pages} {205124} (\bibinfo {year} {2024})}\BibitemShut {NoStop}%
\bibitem [{\citenamefont {van Nieuwenburg}\ \emph {et~al.}(2017)\citenamefont {van Nieuwenburg}, \citenamefont {Liu},\ and\ \citenamefont {Huber}}]{vannieuwenburg2017confusion}%
  \BibitemOpen
  \bibfield  {author} {\bibinfo {author} {\bibfnamefont {E.~P.~L.}\ \bibnamefont {van Nieuwenburg}}, \bibinfo {author} {\bibfnamefont {Y.-H.}\ \bibnamefont {Liu}},\ and\ \bibinfo {author} {\bibfnamefont {S.~D.}\ \bibnamefont {Huber}},\ }\bibfield  {title} {\bibinfo {title} {Learning phase transitions by confusion},\ }\href {https://doi.org/10.1038/nphys4037} {\bibfield  {journal} {\bibinfo  {journal} {Nat. Phys.}\ }\textbf {\bibinfo {volume} {13}},\ \bibinfo {pages} {435} (\bibinfo {year} {2017})}\BibitemShut {NoStop}%
\bibitem [{\citenamefont {Zhou}\ \emph {et~al.}(2026)\citenamefont {Zhou}, \citenamefont {Zhang}, \citenamefont {Wetzel}, \citenamefont {Melko},\ and\ \citenamefont {Luo}}]{zhou2026autonomous}%
  \BibitemOpen
  \bibfield  {author} {\bibinfo {author} {\bibfnamefont {S.}~\bibnamefont {Zhou}}, \bibinfo {author} {\bibfnamefont {Y.}~\bibnamefont {Zhang}}, \bibinfo {author} {\bibfnamefont {S.}~\bibnamefont {Wetzel}}, \bibinfo {author} {\bibfnamefont {R.}~\bibnamefont {Melko}},\ and\ \bibinfo {author} {\bibfnamefont {X.-Z.}\ \bibnamefont {Luo}},\ }\href@noop {} {\bibinfo {title} {Autonomous phase discovery}} (\bibinfo {year} {2026}),\ \Eprint {https://arxiv.org/abs/2609.33802} {arXiv:2609.33802 [quant-ph]} \BibitemShut {NoStop}%
\bibitem [{\citenamefont {Liu}\ \emph {et~al.}(2026{\natexlab{b}})\citenamefont {Liu}, \citenamefont {Preskill},\ and\ \citenamefont {Huang}}]{liu2026certified}%
  \BibitemOpen
  \bibfield  {author} {\bibinfo {author} {\bibfnamefont {Y.}~\bibnamefont {Liu}}, \bibinfo {author} {\bibfnamefont {J.}~\bibnamefont {Preskill}},\ and\ \bibinfo {author} {\bibfnamefont {H.-Y.}\ \bibnamefont {Huang}},\ }\href@noop {} {\bibinfo {title} {Certified discovery of quantum phase diagrams}} (\bibinfo {year} {2026}{\natexlab{b}}),\ \Eprint {https://arxiv.org/abs/2611.25064} {arXiv:2611.25064 [quant-ph]} \BibitemShut {NoStop}%
\bibitem [{\citenamefont {Hauschild}\ \emph {et~al.}(2024)\citenamefont {Hauschild}, \citenamefont {Unfried}, \citenamefont {Anand}, \citenamefont {Andrews}, \citenamefont {Bintz}, \citenamefont {Borla}, \citenamefont {Divic}, \citenamefont {Drescher}, \citenamefont {Geiger}, \citenamefont {Hefel}, \citenamefont {H{\'e}mery}, \citenamefont {Kadow}, \citenamefont {Kemp}, \citenamefont {Kirchner}, \citenamefont {Liu}, \citenamefont {M{\"o}ller}, \citenamefont {Parker}, \citenamefont {Rader}, \citenamefont {Romen}, \citenamefont {Scalet}, \citenamefont {Schoonderwoerd}, \citenamefont {Schulz}, \citenamefont {Soejima}, \citenamefont {Thoma}, \citenamefont {Wu}, \citenamefont {Zechmann}, \citenamefont {Zweng}, \citenamefont {Mong}, \citenamefont {Zaletel},\ and\ \citenamefont {Pollmann}}]{tenpy2024}%
  \BibitemOpen
  \bibfield  {author} {\bibinfo {author} {\bibfnamefont {J.}~\bibnamefont {Hauschild}}, \bibinfo {author} {\bibfnamefont {J.}~\bibnamefont {Unfried}}, \bibinfo {author} {\bibfnamefont {S.}~\bibnamefont {Anand}}, \bibinfo {author} {\bibfnamefont {B.}~\bibnamefont {Andrews}}, \bibinfo {author} {\bibfnamefont {M.}~\bibnamefont {Bintz}}, \bibinfo {author} {\bibfnamefont {U.}~\bibnamefont {Borla}}, \bibinfo {author} {\bibfnamefont {S.}~\bibnamefont {Divic}}, \bibinfo {author} {\bibfnamefont {M.}~\bibnamefont {Drescher}}, \bibinfo {author} {\bibfnamefont {J.}~\bibnamefont {Geiger}}, \bibinfo {author} {\bibfnamefont {M.}~\bibnamefont {Hefel}}, \bibinfo {author} {\bibfnamefont {K.}~\bibnamefont {H{\'e}mery}}, \bibinfo {author} {\bibfnamefont {W.}~\bibnamefont {Kadow}}, \bibinfo {author} {\bibfnamefont {J.}~\bibnamefont {Kemp}}, \bibinfo {author} {\bibfnamefont {N.}~\bibnamefont {Kirchner}}, \bibinfo {author} {\bibfnamefont {V.~S.}\ \bibnamefont {Liu}}, \bibinfo {author} {\bibfnamefont {G.}~\bibnamefont {M{\"o}ller}},
  \bibinfo {author} {\bibfnamefont {D.}~\bibnamefont {Parker}}, \bibinfo {author} {\bibfnamefont {M.}~\bibnamefont {Rader}}, \bibinfo {author} {\bibfnamefont {A.}~\bibnamefont {Romen}}, \bibinfo {author} {\bibfnamefont {S.}~\bibnamefont {Scalet}}, \bibinfo {author} {\bibfnamefont {L.}~\bibnamefont {Schoonderwoerd}}, \bibinfo {author} {\bibfnamefont {M.}~\bibnamefont {Schulz}}, \bibinfo {author} {\bibfnamefont {T.}~\bibnamefont {Soejima}}, \bibinfo {author} {\bibfnamefont {P.}~\bibnamefont {Thoma}}, \bibinfo {author} {\bibfnamefont {Y.}~\bibnamefont {Wu}}, \bibinfo {author} {\bibfnamefont {P.}~\bibnamefont {Zechmann}}, \bibinfo {author} {\bibfnamefont {L.}~\bibnamefont {Zweng}}, \bibinfo {author} {\bibfnamefont {R.~S.~K.}\ \bibnamefont {Mong}}, \bibinfo {author} {\bibfnamefont {M.~P.}\ \bibnamefont {Zaletel}},\ and\ \bibinfo {author} {\bibfnamefont {F.}~\bibnamefont {Pollmann}},\ }\bibfield  {title} {\bibinfo {title} {Tensor network {Python} ({TeNPy}) version 1},\ }\href
  {https://doi.org/10.21468/SciPostPhysCodeb.41} {\bibfield  {journal} {\bibinfo  {journal} {SciPost Phys. Codebases}\ ,\ \bibinfo {pages} {41}} (\bibinfo {year} {2024})}\BibitemShut {NoStop}%
\end{thebibliography}%
